\documentclass[lettersize,journal]{IEEEtran}

\usepackage{amsmath,amsfonts,amssymb,amsthm}
\usepackage{algorithm}
\usepackage{algpseudocode}
\usepackage{array}
\usepackage[caption=false,font=normalsize,labelfont=sf,textfont=sf]{subfig}
\usepackage{textcomp}
\usepackage{stfloats}
\usepackage{url}
\usepackage{verbatim}
\usepackage{graphicx}
\usepackage{cite}
\usepackage{booktabs}
\usepackage{xcolor}
\usepackage{enumitem}
\usepackage{orcidlink}
\theoremstyle{definition}
\newtheorem{definition}{Definition}
\newtheorem{example}{Example}

\hypersetup{hidelinks}

\begin{document}
\bstctlcite{IEEEtranBSTControl}
\title{CoRE: An Agentic Framework for Relational Schema Evolution}

\author{
Runze~Li\,\orcidlink{0009-0004-1695-1422},
Hanchen~Wang\,\orcidlink{0000-0003-3158-9586},
Ying~Zhang\,\orcidlink{0000-0002-2674-1638},
and~Wenjie~Zhang\,\orcidlink{0000-0001-6572-2600}%
\thanks{R. Li and W. Zhang are with the University of New South Wales, Sydney, Australia (e-mail: runze.li1@unsw.edu.au; wenjie.zhang@unsw.edu.au).}%
\thanks{H. Wang and Y. Zhang are with the University of Technology Sydney, Sydney, Australia (e-mail: hanchen.wang@uts.edu.au; ying.zhang@uts.edu.au).}%
}

\maketitle

\begin{abstract}
When a new table arrives at a relational database (RDB), the system must determine whether to insert its rows into an existing relation, extend that relation with new attributes, or create a new relation.
Schema correspondences can suggest related columns, but do not determine the role of the incoming rows or the structural changes needed to accommodate them.
We formulate this task as \emph{incoming-table-driven RDB evolution} and present \textsc{CoRE}, a hybrid agentic framework combining semantic profiling and relational candidate selection with joint database-level evolution reasoning.
\textsc{CoRE} compiles the inferred transformation into an explicit proposal and assesses a before-and-after preview through deterministic structural checks and large language model (LLM)-based semantic plausibility assessment.
Across 1,100 controlled cases spanning four database benchmarks, \textsc{CoRE} achieves the highest decision macro-F1, target-table accuracy, and proposal F1 among the evaluated methods, exceeding a single-shot LLM baseline by up to 27.9 percentage points in decision macro-F1.
The source code and accompanying artifacts are available at \url{https://github.com/RazeenLI/CoRE.git}.
\end{abstract}


\section{Introduction}
\label{sec:introduction}

\IEEEPARstart{R}{elational} database schemas rarely remain fixed over the lifetime of the systems they support.
As application requirements shift, a schema must evolve to capture concepts and relationships that were not anticipated in its original design~\cite{Curino2008PRISM,Terwilliger2010MoDEF}.
In long-lived enterprise software, persistent database schemas co-evolve alongside application and conceptual models as functionality expands~\cite{Terwilliger2010MoDEF}.
Scientific and biomedical repositories undergo similar adaptations as experimental protocols and domain requirements develop over time~\cite{Rubin2002Pharmacogenomics,Mungall2007Chado,Corwin2007DynamicTables}.
This recurring lifecycle is known as \textbf{schema evolution}.
Schema evolution affects not only database structure but also existing data and dependent applications.
Changes can invalidate assumptions embedded in stored data, queries, constraints, and application code, requiring coordinated migration and maintenance to preserve correctness and availability~\cite{Curino2008PRISM,Terwilliger2010MoDEF}.
Recent studies further show that routine schema modifications can substantially degrade downstream applications built against earlier schema versions~\cite{Zhang2025EvoSchema}.
Relational schema evolution is thus a recurring maintenance requirement: long-lived RDBs must continually adapt their structure while preserving existing data and dependent workloads.

\begin{figure}
\centering
\includegraphics[width=\linewidth]{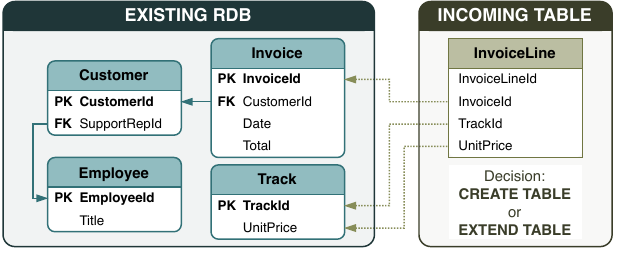}
\caption{Creating \texttt{InvoiceLine} from incoming rows.}
\label{fig:example}
\end{figure}

In practice, however, deciding how a relational database should evolve remains anchored in evolution intent supplied by database administrators, developers, or external specifications.
Early schema-evolution systems such as PRISM assume that a desired change has already been proposed by the DBA, focusing instead on deriving its consequences for data migration, query rewriting, and application compatibility~\cite{Curino2008PRISM,Curino2013Automating}.
More recent tools require substantially less low-level specification, yet retain the separation between deciding the intended evolution and executing it.
EvolveDB, for instance, allows an administrator to edit the target schema at the model level and automatically derives a migration strategy from the diff between the current and evolved models~\cite{Eckwert2025EvolveDB}.
Schema-change recommendation has also been studied from historical edit patterns, such as mining recurring modifications from Wikipedia tables to suggest analogous changes for user-curated web tables~\cite{Bleifuss2025SchemaRecommendation}.
Existing systems simplify change specification, automate migration planning, or recommend schema changes.
However, they still require a target model, a planned edit, or historical change patterns.
The missing step is to automatically infer whether and how an incoming table should change the existing database schema.

We formulate this missing decision as \emph{incoming-table-driven RDB evolution}: determining whether incoming rows should populate an existing relation, extend one with new attributes, or form a new relation, together with the requisite attribute and structural actions.
This decision must be resolved at the database level by interpreting the incoming table within the context of the existing structure rather than in isolation.

\begin{example}[Incoming-table-driven RDB evolution]
\label{ex:invoice-line}
Figure~\ref{fig:example} illustrates this task for an incoming \path{InvoiceLine} table and an existing RDB containing the related \path{Invoice} and \path{Track} relations.
The incoming rows describe individual invoice lines, each linking an existing invoice to a purchased track at a recorded price.
Although these attributes overlap with both existing relations, the table captures a many-to-many associative concept that neither relation represents on its own.
The evolution decision must therefore determine how this new concept fits into the broader database topology rather than merely aligning its columns with existing attributes.
Specifically, the evolved RDB instantiates \path{InvoiceLine} as a new relation and connects it to \path{Invoice} and \path{Track} through foreign keys.
The resulting schema represents the incoming information without changing the row granularity of the existing \path{Invoice} and \path{Track} relations.
\end{example}

\textbf{Schema matching} aligns schema elements across heterogeneous sources~\cite{Rahm2001SchemaMatching,Liu2025Magneto}.
While these alignments reveal how incoming attributes relate to the existing schema, they cannot dictate the relational role of the incoming rows or the structural evolution needed to represent them.
\textbf{Table discovery} retrieves existing tables that are semantically related, joinable, or unionable with a query table~\cite{Khatiwada2023SANTOS,Fan2023Starmie,Kayali2024Chorus}.
It helps narrow down relevant relational context, yet stops short of specifying how that context should be modified to ingest the incoming information.
Meanwhile, \textbf{schema and data integration} combines heterogeneous tables by inferring correspondences and applying integration semantics~\cite{Khatiwada2022ALITE}.
We focus on a localized evolution decision for an existing RDB: jointly selecting the operation, primary target relation, attribute placements, and structural actions required to incorporate an incoming table while preserving unaffected structure.

Automating this database-level evolution decision introduces three technical challenges.
\textbf{Semantic and granularity ambiguity.}
Column names, cell values, and pairwise matches alone can leave
the incoming table's semantic subject and row granularity ambiguous.
\textbf{Relational-context complexity.}
Reasoning over the full RDB introduces irrelevant relations and spurious matches, whereas greedily selecting a single relation strips away the multi-table context needed to identify associative relations (as in Example~\ref{ex:invoice-line}).
\textbf{Global consistency.}
Choosing an evolution operation also constrains attribute placement and the resulting foreign-key relationships.

Practical automation must also control data exposure, represent proposed changes explicitly, and validate them before application.
In enterprise settings, incoming tables often contain sensitive records, requiring reasoning to remain effective using schema metadata and semantic profiles alone when raw cell values cannot be exposed.
Free-form natural-language judgments cannot unambiguously specify a physical update, so the system must emit explicit, inspectable structural actions.
Candidate updates undergo structural and semantic validation with bounded revision before execution.
Structured intermediate states expose where an erroneous decision originates, 
helping trace decisions and localize failures across the workflow.
Each committed update becomes the baseline schema for subsequent arrivals, so uncorrected errors can compound. 

We develop \textsc{CoRE}, a hybrid agentic framework for determining how an incoming table should evolve an existing RDB.
Deterministic components handle retrieval, proposal construction, and structural preview checks.
The framework has three stages: \emph{Evidence Preparation}, \emph{Evolution Reasoning}, and \emph{Proposal Construction and Validation}.
In \emph{Evidence Preparation}, semantic profiling characterizes the incoming table, while candidate selection identifies relevant existing relations.
When raw values cannot be exposed, evolution reasoning uses schemas, constraints, and semantic profiles.
In \emph{Evolution Reasoning}, the system jointly infers the operation, target relation, attribute placements, and structural relationships.
In \emph{Proposal Construction and Validation}, it compiles these decisions into an explicit proposal and assesses a before-and-after preview through deterministic structural checks and LLM-based semantic plausibility assessment with bounded revision.
An approved proposal can then be applied to produce the updated RDB state used for subsequent arrivals.

Our contributions are threefold:
\begin{itemize}[
    leftmargin=1.4em,
    labelsep=0.5em,
    topsep=2pt,
    itemsep=2pt,
    parsep=0pt,
    partopsep=0pt
]
\item \textbf{Incoming-table-driven RDB evolution.}
We identify and formulate the missing database-level decision between relational evidence and schema-change execution: determining how an incoming table should evolve an existing RDB.

\item \textbf{Hybrid agentic evolution.}
We introduce \textsc{CoRE}, a hybrid agentic framework combining semantic profiling and joint evolution reasoning with deterministic context selection, explicit proposal compilation, and preview-based structural and semantic validation with revision.

\item \textbf{Benchmark and empirical evaluation.}
We construct 1,100 evolution cases across four database benchmarks, covering three operations and varying relational-context sizes.
\textsc{CoRE} improves decision macro-F1 over the single-shot LLM baseline by up to 27.9 percentage points.
\end{itemize}

\begin{figure*}
  \centering
  \includegraphics[width=\linewidth]{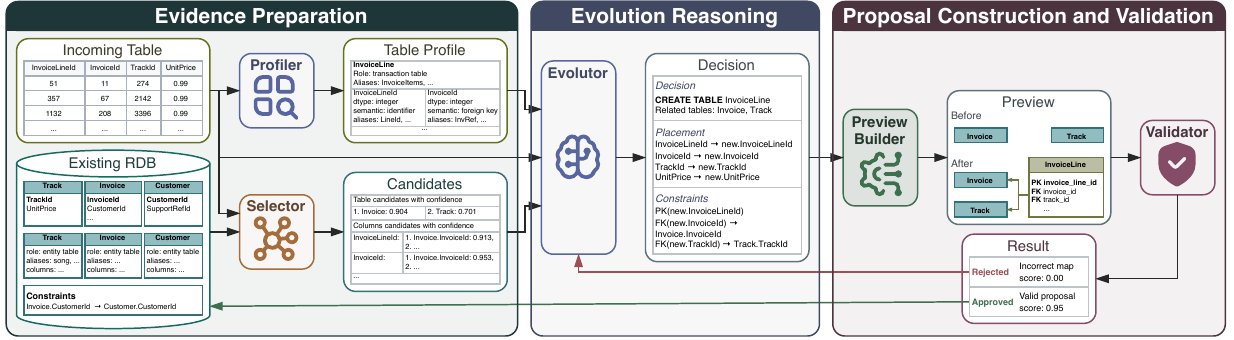}
  \caption{CoRE workflow for incoming-table-driven RDB evolution.}
  \label{fig:framework}
\end{figure*}

\section{Problem Definition}
\label{sec:problem}


Let an RDB state be $D=(S,C,I)$, where $S$ contains relation schemas, $C$ contains integrity constraints and auxiliary structural information, and $I$ contains the available relation tuples.
The system receives one incoming table $T=(S_T,I_T)$, where $S_T$ is its schema and $I_T$ contains sampled tuples.
For any relation schema $R$, including the incoming schema $S_T$, let $\operatorname{attr}(R)$ denote its attributes.
The \emph{row granularity} of a relation describes what one tuple represents.

\subsection{Evolution Proposal}
An evolution proposal is a tuple $Q=(o,A_S,A_C)$, where $o$ is the evolution operation, $A_S$ contains table actions with nested column actions, and $A_C$ contains supported structural actions.
Each table action identifies an existing or newly created target relation; its column actions place incoming attributes in that relation.
The operation $o$ belongs to $\mathcal{O}=\{\textsc{Insert},\textsc{Extend},\textsc{Create}\}$, with the following semantics:
\begin{description}[leftmargin=0pt, labelindent=0pt, topsep=0pt, partopsep=0pt, itemsep=0pt, parsep=0pt]
    \item[\textsc{Insert}.] The incoming rows are additional instances of an existing relation $R$, and every attribute of the incoming table maps to an existing attribute of $R$.
    \item[\textsc{Extend}.] The incoming table describes the semantic subject of an existing relation $R$ and supplies one or more new attributes that must be added to $R$.
    \item[\textsc{Create}.] The incoming table describes a distinct semantic subject that requires a new relation $R$.
\end{description}
Although \textsc{Insert} leaves the existing database schema unchanged, it is included as the null schema-change outcome because the system must determine whether an incoming table requires structural evolution at all.
The proposal also guides placement of the sampled incoming tuples.

\subsection{Task Definition}
\begin{definition}[Incoming-Table-Driven Evolution]
Given an RDB state $D$ and an incoming table $T$, an incoming-table-driven evolution is a transition
\[
D \xrightarrow[T]{Q} D',
\]
where $D'$ is the resulting RDB state.
The transition must satisfy:
(i) the operation and attribute placements reflect the semantics and row granularity of $T$ in the context of $D$;
(ii) every incoming attribute is assigned exactly once, all schema references resolve in $D'$, and the supported structural actions are valid and mutually consistent, as made precise by Definition~\ref{def:wf-proposal}; and
(iii) unaffected relation schemas and structural information remain unchanged.
\end{definition}

\section{Motivation}
\label{sec:motivation}

\subsection{From Correspondence to Coherence}
Attribute-level schema matching establishes correspondence by identifying matching columns.
Schema evolution also requires coherence: the operation, attribute placements, and relation structure must agree with what each incoming row represents.
Example~\ref{ex:invoice-line} illustrates this distinction.
Although attributes of \path{InvoiceLine} align locally with \path{Invoice} and \path{Track}, pairwise matches fail to capture that the incoming rows represent a distinct transactional line-item relation.
Specifically, \path{InvoiceLine.UnitPrice} matches \path{Track.UnitPrice}, yet merging it into \path{Track} would conflate historical transaction prices with catalog list prices.
Resolving this requires reasoning jointly over the semantic subject and row granularity within the surrounding relational topology.

Evolution decisions are also tightly coupled: instantiating a new relation dictates where attributes reside and which tables it must reference via foreign keys.
Deciding placements and constraints independently yields locally reasonable choices that assemble into an invalid schema.
Evolution must thus be synthesized as a single, coherent proposal.

\subsection{Design Considerations}
\textbf{Holistic semantic profiling.}
Columns with similar names and types can serve different semantic roles.
Reasoning requires semantic profiles characterizing the incoming subject and role.
\textbf{Pruned yet multi-relational context.}
Exposing the entire schema overwhelms reasoning with irrelevant relations, whereas greedily committing to a single table discards the multi-relation neighborhood needed for associative entities.
Retrieval must narrow the RDB while preserving competing hypotheses.
\textbf{Data-minimized operation.}
Because enterprise tables contain confidential records, raw cell values $I_T$ may be restricted.
The architecture must operate effectively from schemas, constraints, and metadata.
\textbf{Executable actions and preview verification.}
Natural-language rationales cannot be executed directly.
Proposals must be compiled into explicit schema and constraint actions, and verified against a structural preview prior to commitment.

\section{Framework and Approach}
\label{sec:framework}

\subsection{Framework Overview}

Evidence Preparation profiles the incoming table and selects a compact relational context.
Evolution Reasoning infers the operation, primary target, attribute placements, and candidate structural relationships from this evidence.
Proposal Construction and Validation compiles the result into explicit actions, previews their effect on the affected RDB structure, and rejects structurally or semantically inconsistent changes before application.
Figure~\ref{fig:framework} shows the resulting workflow.

Given an incoming table $T=(S_T,I_T)$ and the current RDB state
$D_t$, let $\mathcal A_T=\operatorname{attr}(S_T)$ and
$\mathcal R_D$ denote the relations in $D_t$.
\textsc{CoRE} constructs a semantic profile $P_T$ and selected
relational context $\mathcal R_k$, from which the Evolutor produces
$E=(o,R^\ast,\pi,\Gamma)$.
A deterministic Builder converts $E$ into the proposal $Q=(o,A_S,A_C)$
defined in Section~\ref{sec:problem}.
The proposal specifies the evolution operation and the table,
column, and structural actions to apply.
Within Algorithm~\ref{alg:core}, \textsc{ValidateStructure} and \textsc{ValidateSemantics} denote the two internal stages of the single hybrid Validator shown in Figure~\ref{fig:framework}.
Rejected proposals $Q$ return bounded feedback to the Evolutor,
while an approved proposal can be applied to produce the updated
state $D_{t+1}$.
Algorithm~\ref{alg:core} summarizes this execution order and bounded revision process.

\begin{algorithm}[t]
  \caption{CoRE evolution workflow}
  \label{alg:core}
  \small
  \begin{algorithmic}[1]
    \Require Current RDB state $D$, incoming table $T$, maximum validation attempts $H$
    \Ensure Updated state $D'$ or no update
    \State $P_T \gets \Call{Profile}{T}$
    \State $\mathcal{R}_k \gets \Call{Select}{T,D}$
    \State $f \gets \emptyset$
    \For{$h=1,\ldots,H+1$}
      \State $E \gets \Call{Evolve}{T,P_T,\mathcal{R}_k,C,f}$
      \State $Q \gets \Call{Build}{D,T,E}$
      \If{$h>H$}
        \State \Return no update
      \EndIf
      \State $(V_Q^{-},V_Q^{+}) \gets \Call{Preview}{D,T,Q}$
      \State $(g,L_g,u_g) \gets \Call{ValidateStructure}{Q,V_Q^{-},V_Q^{+}}$
      \If{$g=\textsc{Rejected}$}
        \State $f \gets (L_g,u_g)$
        \State \textbf{continue}
      \EndIf
      \State $(r,\sigma,L,u) \gets \Call{ValidateSemantics}{Q,V_Q^{-},V_Q^{+}}$
      \If{$r=\textsc{Approved}$}
        \State \Return $\Call{Apply}{D,T,Q}$
      \EndIf
      \State $f \gets (L,u)$
    \EndFor
    \State \Return no update
  \end{algorithmic}
\end{algorithm}

\subsection{Evidence Preparation}

Evidence Preparation constructs two complementary views of the incoming table. 
Semantic profiling characterizes what the incoming data represents, while candidate selection identifies where relevant relational context may exist without committing to an evolution decision. 

\subsubsection{Semantic Profiling}

The Profiler constructs the following hybrid profile for the incoming table $T$:
\[
P_T=(p_T,\{p_a\}_{a\in\mathcal A_T}),
\qquad
p_a=(d_a,\chi_a,m_a,s_a,c_a,\Lambda_a).
\]
Here, $p_T$ contains the inferred entity, relational role, summary, and aliases, while $p_a$ records attribute $a$'s normalized type, detected patterns, semantic meaning and type, business concept, and aliases.
The deterministic component sets
\[
\chi_a[\rho]=
\mathbf{1}\!\left[
I_T[a]^{+}\neq\varnothing
\land
\forall v\in I_T[a]^{+},\ \rho(v)
\right]
\]
for each supported pattern predicate $\rho$, where $I_T[a]^{+}$ contains the non-null sampled values of $a$.
For example, $\rho$ may test whether a value follows a date format.
The language model infers $p_T$ and the semantic fields of each $p_a$.
Table roles and semantic types $s_a$ use fixed vocabularies, with \textit{unknown} indicating insufficient evidence.

Existing-relation profiles use the same representation as $P_T$
and are retained as persistent metadata derived from the current
RDB state $D_t$.
Reusing these profiles avoids re-profiling the entire RDB for every arrival and provides a common semantic representation for comparing the incoming table with existing relations. 
Only the profile of the incoming table is generated by the Profiler during each evolution run.

\subsubsection{Candidate Selection}

Given the incoming table $T$ and current RDB state $D_t$, the Candidate Selector retrieves related attributes and ranks existing relations.
For attribute $a$ of relation $R$, it serializes
\[
x(R,a)=
\langle R,\ a,\ \operatorname{dtype}(a),\ I_R[a]\rangle
\]
where $I_R[a]$ denotes the available sampled values of $a$ in $R$.
The selector uses the text encoder MPNet~\cite{Song2020MPNet}
to map each serialized column description $x(R,a)$ to an
$\ell_2$-normalized vector $z_{R,a}$.
These vectors are used to retrieve semantically related columns.
For incoming attribute $a_i$ and existing attribute $b$ of $R$, the
retrieval similarity is
$\operatorname{sim}(a_i,b)=z_{T,a_i}^{\top}z_{R,b}$.
Let $\mathcal{C}_i$ contain the $k_c$ relation-qualified attributes
$(R,b)$ with the largest similarity to $a_i$.
Column-level retrieval precedes relation scoring because evidence
for one relation may be distributed across multiple incoming
attributes.
For the $m$ attributes of $T$, the score of relation $R$ is
\[
s(R)=\frac{1}{m}\sum_{i=1}^{m}
\max_{(R,b)\in\mathcal{C}_i}
\operatorname{sim}(a_i,b),
\]
where the maximum over an empty set is zero.
In particular, $a_i$ contributes zero if its candidate set
$\mathcal C_i$ contains no attribute from $R$.
Let $M_R=\{a_i\mid\exists b:(R,b)\in\mathcal C_i\}$ denote the incoming
attributes with at least one retained candidate from $R$.
The sum can therefore be restricted to $M_R$.
For $|M_R|>0$, multiplying and dividing by $|M_R|$ gives
\[
s(R)=
\underbrace{\frac{|M_R|}{m}}_{\operatorname{cov}(R)}
\cdot
\underbrace{\frac{1}{|M_R|}\sum_{a_i\in M_R}
\max_{(R,b)\in\mathcal{C}_i}\operatorname{sim}(a_i,b)}_{\bar\sigma(R)} .
\]
The coverage term $\operatorname{cov}(R)$ is the fraction of incoming attributes with at least one retained candidate from $R$.
The strength term $\bar\sigma(R)$ is the mean of their maximum similarities to retained candidates from $R$.
Consequently, the coverage term penalizes relations that match only a single attribute, such as a shared key, since such a relation has $\operatorname{cov}(R)=1/m$.
This property matters because identifiers frequently recur across many relations of the same RDB.
Since each $\mathcal C_i$ contains $k_c$ attributes, at most $\min(mk_c,|\mathcal R_D|)$ relations receive a nonzero score.
Let $N_A=\sum_{R\in\mathcal R_D}|\operatorname{attr}(R)|$ and let $d$ be the embedding dimension.
Selection requires $O(mN_Ad)$ time for the similarity matrix, $O(mN_A)$ for the per-attribute top-$k_c$ extraction, and $O(mk_c)$ for relation aggregation; we use $k_c=20$ and $k_t=5$.
Relations are ranked by $s(R)$, using the relation name as a deterministic
tie breaker, and the top-$k_t$ relations form the selected context
$\mathcal{R}_k$.
Retaining multiple candidates supports comparison of alternative targets.
Related relations can also provide foreign-key or relation-boundary evidence when creating a new relation.

The retained relations and attribute candidates serve as retrieval evidence rather than final correspondences.
Each retained relation is supplied with its schema, persistent profile, sampled tuples, relation score, and strongest retained attribute evidence.
Detailed relation content is restricted to $\mathcal{R}_k$, while the complete structural information $C$ preserves the surrounding key and foreign-key relationships.

\subsection{Evolution Reasoning}

The Evolutor takes the incoming table $T$, its profile $P_T$, the selected context $\mathcal{R}_k$, and the complete structural information $C$ of $D_t$ as input.
The Evolutor jointly produces
\[
E=(o,R^\ast,\pi,\Gamma),
\]
where $o\in\{\textsc{Insert},\textsc{Extend},\textsc{Create}\}$, $R^\ast$ is the primary target, $\pi$ assigns every incoming attribute to exactly one named attribute of $R^\ast$, and $\Gamma$ contains candidate structural relationships.
For an attribute set, $\pi(\mathcal A_T)=\{\pi(a)\mid a\in\mathcal A_T\}$.
We use $T\simeq R$ to express that the two tables have the same
semantic subject and row granularity; it denotes a semantic judgment
rather than a fixed executable predicate.
Let $\mathcal{M}_k=\{R\in\mathcal{R}_k\mid T\simeq R\}$.
The Evolutor is instructed to produce outputs that satisfy
\[
o=
\begin{cases}
\textsc{Insert}, &
 R^\ast\in\mathcal{M}_k,\
 \pi(\mathcal{A}_T)\subseteq\operatorname{attr}_D(R^\ast),\\[2pt]
\textsc{Extend}, &
 R^\ast\in\mathcal{M}_k,\
 \pi(\mathcal{A}_T)\nsubseteq\operatorname{attr}_D(R^\ast),\\[2pt]
\textsc{Create}, &
 \mathcal{M}_k=\varnothing,\ R^\ast\notin\mathcal{R}_D .
\end{cases}
\]
Here, $\operatorname{attr}_D(R)$ denotes $R$'s current attributes,
with the empty set used for a new relation.
If $\mathcal{M}_k=\varnothing$, the specified operation is \textsc{Create} with a new target relation.
Otherwise, for a selected target $R^\ast\in\mathcal{M}_k$, \textsc{Insert} applies when every placement maps to an existing attribute of $R^\ast$, and \textsc{Extend} applies when at least one placement introduces a new attribute.
Because $T\simeq R$ is a semantic judgment, this specification states
which output is intended.
The Evolutor is prompted to select existing targets and relations referenced by $\Gamma$ from $\mathcal{R}_k$.
Downstream stages check that these references resolve in the database.

The Evolutor selects among these alternatives by jointly assessing the semantic subject and row granularity of the incoming table.
Shared identifiers and joinability provide supporting evidence rather than sufficient decision rules, allowing the Evolutor to reject a superficially similar relation with a different relational role.
The three alternatives are evaluated as an ordered decision list rather
than as an unordered classification.
The Evolutor is prompted to test \textsc{Insert} first and to distinguish \textsc{Extend} from \textsc{Create} by semantic subject only if no selected relation can absorb the incoming rows without new attributes.
This ordering encodes a minimal-change preference: an existing relation is preferred whenever it can absorb the incoming rows without schema changes.
An incoming \texttt{(TrackId, Composer)} table can extend
\texttt{Track} when \texttt{Composer} is absent from its current schema.
The \texttt{InvoiceLine} example requires \textsc{Create}
because each row represents a purchased item.

The Evolutor combines the prepared evidence and optional validation
feedback within a single constrained prompt and returns all structural decisions
in a single response (Figure~\ref{fig:evolutor-prompt}).
The output fields instantiate $E$ as follows: $o=\texttt{decision\_type}$, $R^\ast=\texttt{target\_table}$, $\pi=\texttt{column\_placements}$, whose entries all target $R^\ast$, and $\Gamma=\texttt{constraint\_signals}$.
The fields \texttt{related\_tables} and \texttt{reason} are explanatory and are not compiled into $Q$.

\begin{figure}[t]
  \centering
  \begingroup
  \fontsize{7}{8.2}\selectfont
  \setlength{\tabcolsep}{3pt}
  \renewcommand{\arraystretch}{1.08}
  \begin{tabular}{@{}p{0.17\columnwidth}p{0.77\columnwidth}@{}}
    \hline
    \textbf{Role} &
    Infer one coherent integration or schema-evolution decision for one
    incoming relation. \\
    \textbf{Evidence} &
    \textbf{Incoming:} table schema and sampled values; table-level semantic
    profile; column meanings, semantic types, concepts, and aliases.
    \textbf{Relational context:} top-$k$ existing relations; their schemas,
    profiles, and samples; MPNet column candidates and table-level scores;
    database constraints supplied to the Evolutor. \\
    \textbf{Decision} &
    Return (1) one operation from \texttt{insert\_table},
    \texttt{extend\_table}, or \texttt{create\_table}; (2) the primary target
    relation; (3) the placement of every incoming column; and (4) supported
    PK, FK, unique, or index signals. \\
    \textbf{Rules} &
    Test \texttt{insert\_table} first. Use \texttt{extend\_table} only for the
    same semantic subject, and \texttt{create\_table} for a distinct entity,
    event, or relation. Retrieval is evidence, not a final match; identifiers
    and joinability alone do not imply extension. \\
    \textbf{Revision} &
    After rejection, use the validator issues and summary to revise the
    affected decision, placements, or constraints. \\
    \textbf{Output} &
    \texttt{\{"decision": \{"decision\_type": "...",}
    \texttt{"target\_table": "...", "related\_tables": [...],}
    \texttt{"reason": "..."\}, "column\_placements": \{}
    \texttt{"<source>": \{"source\_column": "...",}
    \texttt{"target\_table": "...", "target\_column": "...",}
    \texttt{"reason": "..."\}\}, "constraint\_signals": [...]\}} \\
    \hline
  \end{tabular}
  \endgroup
  \caption{Evolutor prompt for joint evolution reasoning.}
  \label{fig:evolutor-prompt}
\end{figure}

\subsection{Proposal Construction and Validation}

\subsubsection{Proposal Construction}

The Proposal Builder compiles $E=(o,R^\ast,\pi,\Gamma)$ into the restricted proposal $Q=(o,A_S,A_C)$.
The Builder groups column actions by target relation.
Since $\pi$ places every incoming attribute in $R^\ast$, this yields one table action for $R^\ast$, marked \texttt{map} if $R^\ast\in\mathcal{R}_D$ and \texttt{create} otherwise.
Under that action, every placement $\pi(a)=b$ emits exactly one column action, marked \texttt{map} if $b\in\operatorname{attr}_D(R^\ast)$ and \texttt{create} otherwise.
Thus, schema membership and $\pi$ fully determine $A_S$.
The Builder compiles the structural signals in $\Gamma$ into standardized primary-key, foreign-key, uniqueness, and index actions in $A_C$.

\begin{definition}[Well-formed proposal]
\label{def:wf-proposal}
Write each table action as $(R,\tau,\Phi)$ with $\tau\in\{\texttt{map},\texttt{create}\}$, and each column action in $\Phi$ as $(a,b,\kappa)$ with $\kappa\in\{\texttt{map},\texttt{create}\}$.
A proposal $Q=(o,A_S,A_C)$ is \emph{well formed} with respect to $D$ and $T$ if:
(i)~\emph{total placement}: every $a\in\mathcal A_T$ occurs in exactly one column action;
(ii)~\emph{membership consistency}: $\tau=\texttt{map}$ iff $R\in\mathcal R_D$, and $\kappa=\texttt{map}$ iff $b\in\operatorname{attr}_D(R)$;
(iii)~\emph{operation consistency}: $\operatorname{Cons}(o,A_S)$ is defined as
\[
\begin{cases}
\tau=\texttt{map}\ \land\ \forall(a,b,\kappa)\in\Phi:\kappa=\texttt{map},
    & o=\textsc{Insert},\\
\tau=\texttt{map}\ \land\ \exists(a,b,\kappa)\in\Phi:\kappa=\texttt{create},
    & o=\textsc{Extend},\\
\tau=\texttt{create},
    & o=\textsc{Create}.
\end{cases}
\]
(iv)~\emph{reference resolution}: structural references resolve in the after-state, and foreign keys have equal source and target arity.
\end{definition}

All four conditions are enforced deterministically.
Condition~(ii) holds by construction of the Builder, while conditions~(i), (iii), and~(iv) are checked by the structural gate.
The Evolutor supplies the relational decisions, which the Builder compiles into $Q$ while preserving the operation label $o$.
Inconsistent placements or structural signals remain observable in $Q$ and its preview.
A proposal labeled \textsc{Insert} that creates an attribute,
for example, is rejected and returned to the Evolutor with that issue.
Well-formed proposals proceed to the LLM-based semantic validation stage.

\subsubsection{Hybrid Preview-Based Validation}

Let $\operatorname{tab}(A_S)$ denote the relations modified by
schema actions, and let $\operatorname{src}(A_C)$ and
$\operatorname{ref}(A_C)$ denote the source and referenced
relations of structural actions.
The proposal-induced scope is
\[
\mathcal{R}_Q=
\operatorname{tab}(A_S)
\cup\operatorname{src}(A_C)
\cup\operatorname{ref}(A_C).
\]
The before-view $V_Q^{-}$ restricts the current schema and its
incident constraints to $\mathcal{R}_Q$.
The after-view is obtained by deterministically replaying schema
actions followed by constraint actions:
\[
V_Q^{+}=\delta_{A_C}\!\left(\delta_{A_S}(V_Q^{-},S_T)\right).
\]
Table~\ref{tab:replay} specifies the replay operations $\delta_{A_S}$ and $\delta_{A_C}$.
Schema actions are replayed before structural actions so that a constraint may reference an attribute created by the same proposal, and the attribute order of each modified relation is renormalized after its table action.
Primary keys are replaced; uniqueness constraints, indexes, and foreign keys accumulate.

\begin{table}[t]
  \caption{Replay semantics of proposal actions.}
  \label{tab:replay}
  \centering
  \begingroup
  \fontsize{7}{8.2}\selectfont
  \setlength{\tabcolsep}{3pt}
  \renewcommand{\arraystretch}{1.12}
  \begin{tabular}{@{}p{0.34\columnwidth}p{0.58\columnwidth}@{}}
    \hline
    \textbf{Action} & \textbf{Effect on the working view} \\
    \hline
    $(R,\texttt{create},\Phi)$ & add $R$ with an empty schema, then apply $\Phi$ \\
    $(R,\texttt{map},\Phi)$ & apply $\Phi$ to the existing $R$ \\
    $(a,b,\texttt{create})$ & add $b$ to $R$ with the declared type of $a$ \\
    $(a,b,\texttt{map})$ & no schema change; $a$ is placed in $b$ \\
    $\textsc{PK}(R,X)$ & set the primary key of $R$ to $X$ \\
    $\textsc{UQ}(R,X)$, $\textsc{IX}(R,X)$ & add $X$ to the unique or index set of $R$ \\
    $\textsc{FK}(R,X;R',Y)$ & add $(X,R',Y)$ to the foreign keys of $R$ \\
    \hline
  \end{tabular}
  \endgroup
\end{table}

Every action writes only to the schema or constraint entries of a relation in $\mathcal{R}_Q$.
Hence, for all $R\notin\mathcal{R}_Q$, the schema of $R$ and the constraints declared on $R$ are left unmodified.
The before-view $V_Q^{-}$ also retains foreign keys that reference
$\mathcal{R}_Q$ from outside it.
Let $N(\mathcal{R}_Q)$ denote the external relations that reference,
or are referenced by, a relation in $\mathcal{R}_Q$ through the
retained foreign keys:
\[
\begin{aligned}
N(\mathcal{R}_Q)=\{R\notin\mathcal{R}_Q\mid{}&
\exists R'\in\mathcal{R}_Q:\\
&\textsc{FK}(R,\cdot\,;R',\cdot)\in C\\
&{}\lor\textsc{FK}(R',\cdot\,;R,\cdot)\in C\}.
\end{aligned}
\]
Resolving all preview constraints requires at most the schemas of
$\mathcal{R}_Q\cup N(\mathcal{R}_Q)$.
The schema context passed to validation therefore depends on the
proposal footprint and these one-hop foreign-key neighbors.
This scope applies to validation only; the Evolutor still receives
the selected relations $\mathcal{R}_k$ together with the complete
structural information $C$.
Table~\ref{tab:preview-example} shows these views for the \texttt{InvoiceLine} example.

Let $S_Q^+$ denote the schema component of $V_Q^+$,
$\operatorname{WF}(S)$ schema well-formedness,
$\operatorname{Total}(Q,T)$ the condition that every incoming attribute occurs in exactly one column action, and
$\operatorname{Viol}_C(V)$ the invalid constraint references in a
view. The structural gate accepts exactly when
\[
\begin{aligned}
&\operatorname{WF}(S_Q^{+})
\;\land\;
\operatorname{Total}(Q,T)
\;\land\;
\operatorname{Cons}(o,A_S)\\
&\quad\land\;
\left(
\operatorname{Viol}_C(V_Q^{+})
\setminus
\operatorname{Viol}_C(V_Q^{-})
\right)=\varnothing.
\end{aligned}
\]
It therefore rejects malformed after-schemas, proposals whose column actions omit an incoming attribute or place one more than once, proposals that contradict their declared operation, and newly introduced
constraint violations without attributing pre-existing constraint
issues to the proposal.
Concretely, $\operatorname{WF}(S)$ requires that every relation in $S$ has a nonempty set of validly named attributes and an attribute order that is a permutation of exactly those attributes.
$\operatorname{Viol}_C(V)$ records violations for primary-key, uniqueness, and index declarations that refer to missing relations or attributes.
For foreign keys, it records violations involving missing source or referenced relations or attributes, unequal source and target arities, or incompatible type families.
The type families are numeric, string, temporal, boolean, and binary.
Foreign-key reference columns must form a declared primary or unique key.
These checks operate on metadata only.
Checks requiring a recognized type or a declared key are skipped when that metadata is unavailable; duplicate declarations and instance-level constraint satisfaction are deferred to DBMS-level execution checks.

\begin{table}[t]
  \caption{\texttt{InvoiceLine} before-and-after preview.}
  \label{tab:preview-example}
  \centering
  \begingroup
  \fontsize{7}{8.5}\selectfont
  \setlength{\tabcolsep}{3pt}
  \renewcommand{\arraystretch}{1.15}
  \begin{tabular}{@{}p{0.18\columnwidth}p{0.31\columnwidth}p{0.45\columnwidth}@{}}
    \hline
      & \textbf{Before $V_Q^{-}$} & \textbf{After $V_Q^{+}$} \\
    \hline
    \textbf{Relations} &
      \texttt{Invoice}; \texttt{Track} &
      \texttt{Invoice}; \texttt{InvoiceLine}; \texttt{Track} \\

    \textbf{Schema} &
      \texttt{InvoiceLine} is absent &
      \texttt{InvoiceLine}(\texttt{invoice\_line\_id},\\
      & & \texttt{invoice\_id}, \texttt{track\_id}, \texttt{unit\_price}) \\

    \textbf{Constraints} &
      None &
      PK(\texttt{invoice\_line\_id}) \\
      & &
      FK(\texttt{invoice\_id}) $\rightarrow$ \texttt{Invoice} \\
      & &
      FK(\texttt{track\_id}) $\rightarrow$ \texttt{Track} \\
    \hline
  \end{tabular}
  \endgroup
\end{table}

\begin{figure}
\centering
\includegraphics[width=\linewidth]{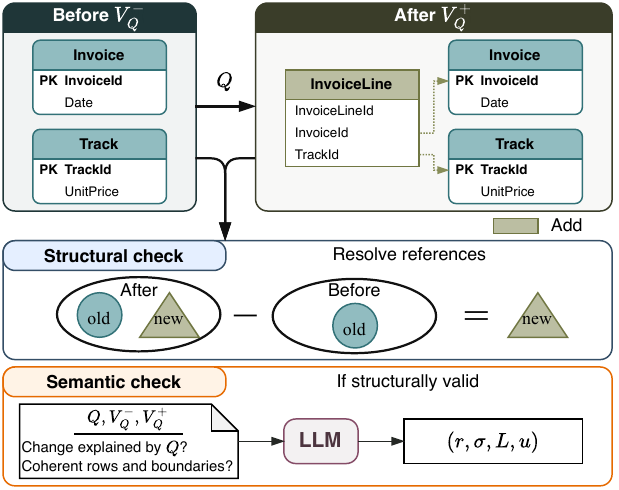}
\caption{Preview-based structural and semantic validation.}
\label{fig:validator-preview}
\end{figure}

A structurally admissible proposal $Q$ is assessed by the LLM-based semantic stage using both preview views.
After deterministic checks of placement completeness and operation consistency, the semantic stage assesses the coherence described in Section~\ref{sec:motivation}.
It evaluates the combined transformation in terms of semantic subject, row granularity, attribute placement, relation boundaries, and structural relationships.
The before-and-after comparison can reveal redundancy, information loss, or an inappropriate merge or separation of semantic subjects that may not be apparent from $Q$ alone.
Figure~\ref{fig:validator-preview} illustrates how the Validator uses the paired previews for structural checks and semantic assessment.

The semantic stage returns $(r,\sigma,L,u)$: a decision $r$, a score $\sigma$, an actionable issue list $L$, and a concise revision summary $u$.
It is prompted with four criteria: whether the after-view is a coherent relational design, whether the before-to-after change is explained by $Q$, whether the resulting attributes and constraints are appropriate, and whether the change introduces redundancy, information loss, or broken relation boundaries.
A deterministic controller then normalizes the output as
\[
\begin{gathered}
\operatorname{route}(r)=
\begin{cases}
\textsc{Approved}, & r=\textsc{Approved},\\
\textsc{Revise}, & \text{otherwise},
\end{cases}\\
\sigma\gets\min(\max(\sigma,0),1),
\end{gathered}
\]
and retains at most eight nonempty issues in $L$.
The controller uses this route to send $Q$ to application or back for revision.

When validation rejects a proposal, the Evolutor receives only
the issue list and revision summary as feedback.
It reuses the unchanged evidence, including the semantic profile
$P_T$ and selected relational context $\mathcal{R}_k$.
It may revise the affected components of $E$, including the operation,
primary target, attribute placements, or structural signals.
The proposal is then rebuilt and revalidated.
The Evolutor uses feedback from only the most recent rejection,
keeping its input bounded across attempts.
Let $H$ denote the maximum number of validation attempts
in Algorithm~\ref{alg:core}.
Profiling uses one LLM call; proposal generation uses at most $H+1$,
and semantic validation uses at most $H$.
These stages therefore make at most $2H+2$ online LLM calls per arrival.
On exhaustion, the final proposal is neither validated nor applied,
and the run returns no update.

\subsubsection{Proposal Application}

In the benchmark workflow, a proposal accepted by the Validator is
committed by replacing only its affected state.
For every relation $R$,
\[
S_{t+1}(R)=
\begin{cases}
S_Q^{+}(R), & R\in\mathcal{R}_Q,\\
S_t(R), & R\notin\mathcal{R}_Q.
\end{cases}
\]
Constraint sections incident to $\mathcal{R}_Q$ are updated
analogously, while unrelated schemas and constraints are preserved.
Incoming tuples are transformed through the column actions $\Phi$ of the target action $(R^\ast,\tau,\Phi)$:
\[
I_{t+1}(R^\ast)=
\begin{cases}
I_t(R^\ast)\uplus\rho_\Phi(I_T), & o=\textsc{Insert},\\
I_t(R^\ast)\oplus_K\rho_\Phi(I_T), & o=\textsc{Extend},\\
\rho_\Phi(I_T), & o=\textsc{Create}.
\end{cases}
\]
Here, $\uplus$ denotes bag union and $\oplus_K$ is the benchmark updater's key-based merge.
The transformation $\rho_\Phi$ applies column actions in their listed order; later assignments overwrite earlier ones.
The merge key $K$ is the primary key of $R^\ast$ when all key attributes are supplied by \texttt{map} actions; otherwise, it is the set of mapped existing attributes.

For each transformed tuple $t'$ and nonempty $K$, the updater selects the first existing tuple $u\in I_t(R^\ast)$ satisfying $u[K]=t'[K]$.
It updates $u$ with all attribute--value pairs in $t'$; null key values compare equal during matching.
If $K$ is empty or no tuple matches, $t'$ is inserted, with unspecified attributes set to null.
Relations other than $R^\ast$ keep their instances.

Unambiguous row completion requires a nonempty key with non-null values that uniquely identifies target tuples, together with consistent incoming values for each key.
The reference \textsc{Extend} cases supply the target relation's key; predicted proposals require the same key alignment.

During application, aliases in persistent profiles are merged without duplication, while the remaining fields of existing profiles are preserved.
Before the next arrival, profiles of created or modified relations are regenerated, while those of unaffected relations are reused.
The resulting $D_{t+1}=(S_{t+1},C_{t+1},I_{t+1})$ becomes the current state for the next arrival.

\begin{table}[tbp]
    \centering
    \caption{Benchmark composition and RDB structure.}
    \label{tab:benchmark-cases}
    \setlength{\tabcolsep}{2.5pt}
    \resizebox{\columnwidth}{!}{
    \begin{tabular}{llrrrrrrrr}
        \toprule
        Dataset & Size & Total & Insert & Extend & Create & Tables & Attrs. & FKs & Pert. \\
        \midrule
        Chinook & Small  & 50  & 10 & 20 & 20 & 3.6  & 20.8  & 2.2  & 23 \\
                & Medium & 60  & 10 & 25 & 25 & 7.3  & 31.1  & 4.8  & 30 \\
                & Large  & 40  & 10 & 15 & 15 & 10.0 & 50.8  & 8.5  & 21 \\
        \midrule
        MONDIAL & Small  & 70  & 10 & 30 & 30 & 4.0  & 16.5  & 1.3  & 35 \\
                & Medium & 100 & 20 & 40 & 40 & 7.7  & 30.8  & 2.6  & 36 \\
                & Large  & 80  & 20 & 30 & 30 & 12.5 & 50.0  & 5.5  & 34 \\
        \midrule
        TPC-DS  & Small  & 60  & 20 & 20 & 20 & 4.2  & 78.0  & 3.0  & 29 \\
                & Medium & 80  & 20 & 30 & 30 & 7.6  & 132.0 & 9.3  & 30 \\
                & Large  & 60  & 20 & 20 & 20 & 12.4 & 217.7 & 28.1 & 34 \\
        \midrule
        Spider  & Small  & 200 & 40 & 80 & 80 & 3.4  & 16.7  & 2.0  & 79 \\
                & Medium & 175 & 35 & 70 & 70 & 6.7  & 31.5  & 5.2  & 75 \\
                & Large  & 125 & 25 & 50 & 50 & 11.1 & 51.4  & 10.9 & 61 \\
        \bottomrule
    \end{tabular}
    }
\end{table}

\begin{table*}[t]
    \centering
    \caption{Evolution quality across four benchmarks.}
    \label{tab:main-results}
    \setlength{\tabcolsep}{1.8pt}
    \renewcommand{\arraystretch}{1.08}
    \resizebox{\textwidth}{!}{%
    \begin{tabular}{lrrrrr rrrrr rrrrr rrrrr}
        \toprule
        & \multicolumn{5}{c}{Chinook}
        & \multicolumn{5}{c}{MONDIAL}
        & \multicolumn{5}{c}{TPC-DS}
        & \multicolumn{5}{c}{Spider} \\
        \cmidrule(lr){2-6}
        \cmidrule(lr){7-11}
        \cmidrule(lr){12-16}
        \cmidrule(lr){17-21}

        Method
        & DMF1 & TAcc & ColF1 & PropF1 & SchEx
        & DMF1 & TAcc & ColF1 & PropF1 & SchEx
        & DMF1 & TAcc & ColF1 & PropF1 & SchEx
        & DMF1 & TAcc & ColF1 & PropF1 & SchEx \\
        \midrule

        \textsc{SANTOS}
        & 0.257 & 0.100 & 0.434 & 0.305 & 0.273
        & 0.245 & 0.160 & 0.402 & 0.302 & 0.332
        & 0.351 & 0.238 & 0.296 & 0.222 & 0.195
        & 0.678 & 0.507 & 0.486 & 0.425 & 0.362 \\

        \textsc{EmbDI}
        & 0.190 & 0.000 & 0.405 & 0.277 & 0.267
        & 0.190 & 0.000 & 0.331 & 0.246 & 0.252
        & 0.173 & 0.000 & 0.230 & 0.163 & 0.085
        & 0.190 & 0.000 & 0.299 & 0.228 & 0.208 \\

        \textsc{Starmie}
        & 0.190 & 0.000 & 0.405 & 0.277 & 0.267
        & 0.199 & 0.020 & 0.337 & 0.252 & 0.260
        & 0.185 & 0.031 & 0.236 & 0.168 & 0.090
        & 0.355 & 0.160 & 0.378 & 0.291 & 0.292 \\

        \textsc{Magneto}
        & 0.537 & 0.733 & 0.431 & 0.384 & 0.320
        & 0.414 & 0.873 & 0.397 & 0.394 & 0.292
        & 0.504 & 0.915 & 0.290 & 0.300 & 0.310
        & 0.534 & 0.843 & 0.466 & 0.437 & 0.312 \\

        \textsc{JL}
        & 0.214 & 0.022 & 0.412 & 0.283 & 0.273
        & 0.190 & 0.000 & 0.331 & 0.246 & 0.252
        & 0.338 & 0.162 & 0.273 & 0.202 & 0.155
        & 0.574 & 0.307 & 0.424 & 0.348 & 0.334 \\

        \textsc{COMA}
        & 0.191 & 0.011 & 0.407 & 0.279 & 0.267
        & 0.201 & 0.053 & 0.356 & 0.265 & 0.280
        & 0.390 & 0.215 & 0.287 & 0.217 & 0.175
        & 0.618 & 0.420 & 0.473 & 0.394 & 0.372 \\

        \midrule

        \textsc{Magneto-llm}
        & 0.737 & 0.967 & 0.702 & 0.604 & \textbf{0.500}
        & 0.833 & 0.960 & 0.685 & 0.633 & 0.524
        & 0.745 & 0.962 & 0.547 & 0.487 & 0.440
        & 0.811 & 0.930 & 0.698 & 0.633 & 0.468 \\

        \textsc{COMA-llm}
        & 0.608 & 0.933 & 0.657 & 0.557 & 0.460
        & 0.743 & 0.893 & 0.688 & 0.611 & 0.548
        & 0.606 & 0.938 & 0.593 & 0.489 & 0.440
        & 0.802 & 0.913 & 0.701 & 0.632 & 0.474 \\

        \textsc{Starmie-llm}
        & 0.612 & 0.922 & 0.661 & 0.559 & 0.473
        & 0.617 & 0.880 & 0.680 & 0.592 & 0.536
        & 0.549 & 0.908 & 0.579 & 0.473 & 0.415
        & 0.652 & 0.900 & 0.697 & 0.613 & 0.470 \\

        \textsc{OneShot}
        & 0.748 & 0.956 & 0.704 & 0.609 & 0.487
        & 0.824 & 0.953 & \textbf{0.737} & 0.663 & \textbf{0.572}
        & 0.590 & 0.962 & \textbf{0.611} & 0.508 & \textbf{0.460}
        & 0.744 & 0.917 & 0.719 & 0.643 & 0.480 \\

        \textsc{CoRE}
        & \textbf{0.927} & \textbf{0.978} & \textbf{0.726} & \textbf{0.642} & \textbf{0.500}
        & \textbf{0.904} & \textbf{0.980} & 0.725 & \textbf{0.671} & 0.540
        & \textbf{0.869} & \textbf{0.985} & 0.586 & \textbf{0.516} & 0.450
        & \textbf{0.906} & \textbf{0.957} & \textbf{0.724} & \textbf{0.670} & \textbf{0.484} \\

        \bottomrule
    \end{tabular}
    }
\end{table*}

\section{Experimental Evaluation}
\label{sec:evaluation}


\subsection{Benchmark}

We construct controlled incoming-table-driven evolution cases from Chinook, a digital-media-store database~\cite{ChinookDatabase}; MONDIAL, a geographic database with a rich relational graph~\cite{May1999MONDIAL}; TPC-DS, a decision-support schema with wide relations and dense referential structure~\cite{Poess2007TPCDS,TPCDS40}; and 166 public training and development databases from Spider~\cite{Yu2018Spider}.
Together, these sources cover compact business schemas, densely connected and wide analytical schemas, and heterogeneous cross-domain databases.

Each case is generated by applying a known withholding transformation to a complete source RDB.
To construct an \textsc{Extend} case, we hide one or more non-key attributes from a relation and place its key and hidden attributes in the incoming table.
For \textsc{Create}, we remove a complete relation and present it as the incoming table.
For \textsc{Insert}, we retain the relation schema and construct the incoming table from sampled source tuples projected onto a subset of its attributes.
A local subset of the remaining relations forms the existing RDB; foreign-key neighbors are preferred, and unrelated relations may be included as distractors.
Reversing the known transformation yields a reproducible reference transition that restores the source-consistent schema while preserving unrelated structure.
The reference proposal records the expected operation, target or created relation, column placements, key and foreign-key actions, affected relations, and preserved relations.

Using a fixed seed, we generate cases in three reference-context sizes: 3--5 relations for Small, 6--9 for Medium, and 10--15 for Large.
We evaluate clean inputs and three perturbation types: table-name renaming, attribute aliases with varying lexical overlap, and attribute-order shuffling.
These transformations affect the presented incoming table but not the reference evolution.
Table~\ref{tab:benchmark-cases} reports the 1,100 cases and the mean structural context of each group.

\subsection{Experimental Setup}

\noindent\textit{Compared methods.}
\textsc{One\allowbreak{}Shot} directly invokes the same Qwen3.5-9B Evolutor with the full RDB context, shared evolution instruction, proposal format, decoding configuration, and sampled rows, but without incoming-table profiling, candidate selection, validation, or revision.
The matching baselines cover embedding retrieval with LLM reranking (\textsc{Magneto}~\cite{Liu2025Magneto}), synthesized semantic indexes (\textsc{SANTOS}~\cite{Khatiwada2023SANTOS}), heterogeneous relational embeddings (\textsc{EmbDI}~\cite{Cappuzzo2020EmbDI}), and contextual table encoding (\textsc{Starmie}~\cite{Fan2023Starmie}).
\textsc{JL} combines Jaccard and normalized Levenshtein similarity~\cite{Jaccard1901,Levenshtein1966}, while \textsc{COMA} combines schema- and instance-level matchers~\cite{Do2002COMA}.
Because these methods do not natively emit evolution proposals, their correspondence evidence is converted through deterministic adapters: \textsc{Magneto} retains its method-specific rules, while the remaining methods share an adapter.
The suffix ``-LLM'' denotes variants that retain their native matcher but replace the deterministic adapter with the same Qwen3.5-9B Evolutor.
These variants receive only matcher-selected evidence and complete structural information and do not use \textsc{CoRE}'s Profiler, Candidate Selector, or Validator.
All methods share the proposal representation and evaluation references; the matching baselines are therefore evaluated as task adaptations rather than on their native tasks.

\noindent\textit{Implementation.}
The online Profiler, Evolutor, and Validator use Qwen3.5-9B in non-thinking mode~\cite{Qwen35ModelCard}, and the controller permits at most three validation attempts ($H=3$).
Existing-relation profiles were generated offline with Qwen3-8B for Chinook, MONDIAL, and TPC-DS and Qwen3.5-9B for Spider~\cite{Qwen3Report,Qwen35ModelCard}.
Profiles are regenerated after withholding using only visible relation schemas and sampled tuples.
Withheld attributes and relations, reference proposals, and expected states are excluded from both retrieval and model inputs.
Candidate selection uses MPNet (all-mpnet-base-v2)~\cite{Song2020MPNet,Reimers2019SentenceBERT} and retains at most five relation candidates.
Results aggregate context sizes within each benchmark.
We conduct the main comparisons and component ablations on all four benchmarks.
Structural fidelity and scale experiments use Chinook and Spider to contrast compact and heterogeneous schemas.
Perturbation robustness experiments use TPC-DS and Spider to contrast dense and cross-domain schemas.

Each case configuration exposes three sampled rows from the incoming table and from each existing relation.
Latency runs use one NVIDIA RTX PRO 6000 Blackwell GPU with 96 GB memory.
Complete prompts, configurations, baseline thresholds, runner settings, and reproduction scripts are provided in the accompanying artifact.

\subsection{Evaluation Metrics}

Decision and proposal metrics use each method's final valid output.
For methods with validation, this is an approved proposal.
Our primary metrics are \textit{decision macro-F1} (DMF1), which measures whether the correct evolution operation, \textsc{Insert}, \textsc{Extend}, or \textsc{Create}, is selected, and \textit{proposal F1} (PropF1), which compares the predicted and reference proposal facts.
Proposal facts include the selected operation, the target or newly created relation, added attributes, and attribute mappings.
Constraint actions are excluded from PropF1. 
Constraint metrics cover the full database constraint state, including all unchanged constraints, which count as matches.
To localize errors, we report \textit{target-table accuracy} (TAcc), computed over \textsc{Insert} and \textsc{Extend} cases, for identifying the correct existing target relation; \textit{column-placement F1} (ColF1) for attribute placement and mapping; and \textit{schema exact match} (SchEx) as a strict final-state metric.
For diagnostic analyses, we compute operation-specific performance, primary-key and foreign-key F1, constraint exact match, decision-action consistency, and non-target preservation.
Precision, recall, and F1 are micro-aggregated unless explicitly reported as macro averages, while exact-match metrics are averaged over cases.
Missing outputs remain in the relevant metric denominator: they count as incorrect decisions, contribute their reference proposal facts as false negatives, and fail applicable exact-match metrics.
Runs that exhaust all proposal attempts return no update and are scored as failed predictions.
Coverage is the fraction of cases with a final valid output.

\begin{table}[t]
    \centering
    \caption{Structural fidelity on Chinook and Spider.}
    \label{tab:structural-results}
    \setlength{\tabcolsep}{2.0pt}
    \renewcommand{\arraystretch}{1.08}
    \resizebox{\columnwidth}{!}{
        \begin{tabular}{lrrrrrrrr}
            \toprule
            & \multicolumn{4}{c}{Chinook}
            & \multicolumn{4}{c}{Spider} \\
            \cmidrule(lr){2-5}
            \cmidrule(lr){6-9}
            Method
            & PKF1 & FKF1 & ConF1 & ConEx
            & PKF1 & FKF1 & ConF1 & ConEx \\
            \midrule








            \textsc{Magneto-llm}
            & 0.971 & 0.924 & 0.941 & 0.347
            & 0.970 & 0.933 & 0.953 & 0.510 \\

            \textsc{COMA-llm}
            & 0.969 & 0.918 & 0.939 & 0.327
            & 0.968 & \textbf{0.934} & 0.952 & 0.498 \\

            \textsc{Starmie-llm}
            & 0.971 & 0.918 & 0.940 & 0.340
            & 0.969 & 0.933 & 0.953 & 0.494 \\

            \textsc{OneShot}
            & \textbf{0.977} & 0.919 & 0.942 & \textbf{0.353}
            & 0.970 & 0.929 & 0.951 & 0.504 \\

            \textsc{CoRE}
            & \textbf{0.977} & \textbf{0.929} & \textbf{0.945} & \textbf{0.353}
            & \textbf{0.973} & 0.933 & \textbf{0.954} & \textbf{0.524} \\

        \bottomrule
        \end{tabular}
    }
\end{table}

\begin{figure}[t]
    \centering

    \includegraphics[width=\columnwidth]{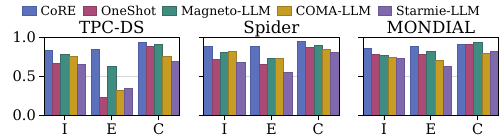}

    \includegraphics[width=\columnwidth]{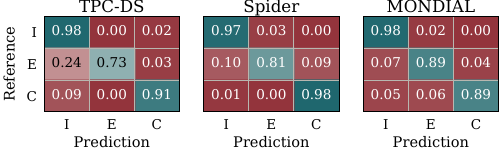}

    \caption{Per-operation F1 and \textsc{CoRE} confusion matrices.}
    \label{fig:operation-analysis}
\end{figure}

\subsection{End-to-End Evolution Quality}

Table~\ref{tab:main-results} shows that \textsc{CoRE} achieves the highest decision macro-F1, target-table accuracy, and proposal F1 on all four benchmarks.
Against the strongest competing method on each benchmark, it improves decision macro-F1 by 0.071--0.179, target-table accuracy by 0.011--0.027, and proposal F1 by 0.008--0.033.
Compared with \textsc{OneShot}, its decision macro-F1 improvement ranges from 0.080 on MONDIAL to 0.279 on TPC-DS.
For column placement and schema exact match, \textsc{CoRE} leads on Chinook and Spider, while \textsc{OneShot} obtains higher values on MONDIAL and TPC-DS (tied with \textsc{Starmie-llm} for MONDIAL schema exact match).

Compared with the matching-based baselines, \textsc{CoRE} achieves higher decision macro-F1 and proposal F1 than both their deterministic and LLM-adapted variants on every benchmark.
Adding the shared Evolutor consistently improves all three matchers over their deterministic-tail counterparts, showing that evolution reasoning makes their matching evidence more useful.
Nevertheless, this adaptation does not close the gap: even \textsc{Magneto-llm}, the strongest adapted matcher, remains behind \textsc{CoRE} in decision macro-F1 on every benchmark.
Because all adapted matchers share the Evolutor, \textsc{CoRE}'s remaining advantage indicates value from its semantic profiles, focused candidate context, and validation.

\begin{table}[t]
    \centering
    \caption{Action quality given correct operation decisions.}
    \label{tab:error-results}
    \scriptsize
    \setlength{\tabcolsep}{1.8pt}
    \resizebox{\columnwidth}{!}{
    \begin{tabular}{lcccccccc}
        \toprule
        & \multicolumn{2}{c}{Chinook}
        & \multicolumn{2}{c}{MONDIAL}
        & \multicolumn{2}{c}{TPC-DS}
        & \multicolumn{2}{c}{Spider} \\
        \cmidrule(lr){2-3}
        \cmidrule(lr){4-5}
        \cmidrule(lr){6-7}
        \cmidrule(lr){8-9}
        Method
        & A-F1$\uparrow$ & WA$\downarrow$
        & A-F1$\uparrow$ & WA$\downarrow$
        & A-F1$\uparrow$ & WA$\downarrow$
        & A-F1$\uparrow$ & WA$\downarrow$ \\
        \midrule








        \textsc{Magneto-llm}
        & 0.661 & 0.607
        & 0.692 & 0.584
        & 0.726 & 0.463
        & 0.701 & 0.588 \\

        \textsc{COMA-llm}
        & 0.625 & 0.670
        & 0.676 & 0.606
        & 0.661 & 0.542
        & 0.717 & 0.547 \\

        \textsc{Starmie-llm}
        & 0.618 & 0.695
        & 0.667 & 0.640
        & 0.627 & 0.587
        & 0.678 & 0.626 \\

        \textsc{OneShot}
        & 0.670 & 0.596
        & 0.703 & 0.574
        & 0.652 & 0.568
        & 0.709 & 0.563 \\

        \textsc{CoRE}
        & \textbf{0.702} & \textbf{0.536}
        & \textbf{0.729} & \textbf{0.509}
        & \textbf{0.741} & \textbf{0.425}
        & \textbf{0.727} & \textbf{0.518} \\

        \bottomrule
    \end{tabular}
    }
\end{table}

\begin{figure}[t]
    \centering
    \includegraphics[width=\columnwidth]{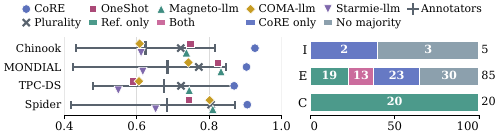}
    \caption{Human decisions versus LLM-based methods.}
    \label{fig:human-decisions}
\end{figure}

\begin{table*}[t]
    \centering
    \caption{Component ablations across four benchmarks.}
    \label{tab:ablation-results}
    \scriptsize
    \setlength{\tabcolsep}{2.0pt}
    \resizebox{\textwidth}{!}{%
    \begin{tabular}{lrrrrr rrrrr rrrrr rrrrr}
        \toprule
        & \multicolumn{5}{c}{Chinook}
        & \multicolumn{5}{c}{MONDIAL}
        & \multicolumn{5}{c}{TPC-DS}
        & \multicolumn{5}{c}{Spider} \\
        \cmidrule(lr){2-6}
        \cmidrule(lr){7-11}
        \cmidrule(lr){12-16}
        \cmidrule(lr){17-21}

        Method
        & DMF1 & TAcc & ColF1 & PropF1 & SchEx
        & DMF1 & TAcc & ColF1 & PropF1 & SchEx
        & DMF1 & TAcc & ColF1 & PropF1 & SchEx
        & DMF1 & TAcc & ColF1 & PropF1 & SchEx \\
        \midrule

        \textsc{CoRE}
        & \textbf{0.927} & \textbf{0.978} & \textbf{0.726} & 0.642 & \textbf{0.500}
        & \textbf{0.904} & \textbf{0.980} & \textbf{0.725} & \textbf{0.671} & 0.540
        & \textbf{0.869} & \textbf{0.985} & 0.586 & 0.516 & 0.450
        & \textbf{0.906} & \textbf{0.957} & \textbf{0.724} & \textbf{0.670} & \textbf{0.484} \\

        w/o Profiler
        & 0.917 & 0.967 & \textbf{0.726} & \textbf{0.645} & \textbf{0.500}
        & 0.854 & 0.953 & 0.723 & 0.659 & 0.552
        & 0.827 & \textbf{0.985} & \textbf{0.598} & 0.529 & 0.460
        & 0.869 & 0.920 & 0.704 & 0.648 & 0.458 \\

        w/o Selector
        & 0.922 & 0.922 & 0.713 & 0.630 & 0.453
        & 0.869 & 0.927 & 0.711 & 0.655 & \textbf{0.560}
        & 0.805 & 0.954 & 0.595 & \textbf{0.531} & \textbf{0.465}
        & 0.901 & 0.920 & 0.720 & 0.665 & 0.472 \\

        w/o Validator
        & 0.884 & \textbf{0.978} & 0.724 & 0.640 & \textbf{0.500}
        & 0.890 & \textbf{0.980} & 0.706 & 0.657 & 0.516
        & 0.735 & \textbf{0.985} & 0.546 & 0.493 & 0.440
        & 0.848 & \textbf{0.957} & 0.718 & 0.659 & 0.478 \\

        \bottomrule
    \end{tabular}
    }
\end{table*}

\textsc{Magneto} and \textsc{Magneto-llm} leave cases without evaluable output (at most 21 of 200 cases, on TPC-DS). Missing outputs and runs that end without an approved proposal are scored as failures under the rules above.

Table~\ref{tab:structural-results} reports key and constraint fidelity for LLM-based methods on Chinook and Spider.
\textsc{CoRE} leads or ties on seven of eight metrics and trails the best Spider FKF1 by 0.001.
Constraint exact match is lower than constraint F1 because it requires the full constraint set.
Across benchmarks, \textsc{CoRE} preserves non-target relations in 98.0\%--100.0\% of cases.

\subsection{Error and Failure Analysis}

\subsubsection{Per-Operation Results}

Figure~\ref{fig:operation-analysis} compares \textsc{CoRE} with \textsc{OneShot} and three matcher-plus-LLM adapters by reference operation on TPC-DS, Spider, and MONDIAL, and reports \textsc{CoRE}'s normalized confusion matrices.
\textsc{CoRE}'s largest per-operation advantage is on \textsc{Extend}, particularly on TPC-DS; 17 of its 70 extension cases are misclassified as \textsc{Insert}.

Table~\ref{tab:error-results} reports action F1 among cases with a correct operation decision (A-F1) and the fraction of correctly classified cases whose operation-specific action set is not exact (WA).
\textsc{CoRE} has the highest A-F1 and lowest WA among the methods in Table~\ref{tab:error-results} on all four benchmarks. Since the correctly classified subset differs by method, these conditional metrics characterize action quality within each method.

Two cases illustrate where errors arise and how validation intervenes.
In Spider-L-0022, the correct \texttt{product\_suppliers} relation is retrieved, but the Evolutor treats the incoming attribute \texttt{total\_amount\_purchased} as equivalent to the existing \texttt{total\_\allowbreak value\_\allowbreak purchased} and predicts \textsc{Insert} instead of the reference \textsc{Extend}; the error thus arises in evolution reasoning rather than retrieval.
In Spider-L-0089, the Validator rejects mapping \texttt{department\_\allowbreak name} to the key attribute \texttt{department\_id}; the revision correctly extends \texttt{departments} with \texttt{department\_name}.


\subsubsection{Comparison with Human Decisions}

Ten annotators with database research experience independently labeled the evolution operation for all 1,100 benchmark cases under a shared protocol. 
Blinded to the reference and all method outputs, they inspected the existing and incoming schemas, keys, and up to three rows per relation, and could select multiple plausible operations; each selected operation counts as a prediction in decision macro-F1.
For plurality voting, all operations tied for the highest vote count are included in the predicted set.

Figure~\ref{fig:human-decisions} shows that \textsc{CoRE} exceeds the mean annotator and plurality vote on every benchmark; only the strongest annotator matches it on TPC-DS (0.869). Agreement is moderate (Fleiss' $\kappa=0.41$; pairwise exact-set agreement 59.3\%). 
Against the reference labels, mean annotator F1 is 0.601 for \textsc{Insert}, 0.588 for \textsc{Extend}, and 0.845 for \textsc{Create}.

\textsc{CoRE} matches the human annotators' plurality choice in 82.9\% of cases, versus 79.2\% for \textsc{OneShot} and 77.2\% for \textsc{Magneto-llm}. Among the 110 cases where \textsc{CoRE}'s operation differs from the reference, at least six annotators support only the reference in 39 cases, only \textsc{CoRE} in 25, both in 13, and neither with a majority in 33; 85 cases have an \textsc{Extend} reference. Many remaining operation errors therefore occur in cases annotators also find ambiguous.

\begin{table}[t]
    \centering
    \caption{Candidate retrieval and relation reduction.}
    \label{tab:retrieval-results}
    \scriptsize
    \setlength{\tabcolsep}{2.7pt}
    \resizebox{\columnwidth}{!}{
    \begin{tabular}{llrrrr rrr}
        \toprule
        & &
        \multicolumn{4}{c}{Target table}
        & \multicolumn{3}{c}{Target column} \\
        \cmidrule(lr){3-6}
        \cmidrule(lr){7-9}
        Dataset & Size
        & H@1 & H@5 & MRR & Rel.Red.
        & H@1 & H@5 & MRR \\
        \midrule

        Chinook
        & Small
        & 0.933 & 1.000 & 0.961 & 0.000
        & 0.877 & 0.982 & 0.924 \\

        & Medium
        & 1.000 & 1.000 & 1.000 & 0.332
        & 0.890 & 0.973 & 0.927 \\

        & Large
        & 0.960 & 1.000 & 0.980 & 0.520
        & 0.877 & 1.000 & 0.924 \\

        \midrule

        MONDIAL
        & Small
        & 0.925 & 1.000 & 0.963 & 0.004
        & 0.918 & 1.000 & 0.953 \\

        & Medium
        & 0.950 & 1.000 & 0.975 & 0.361
        & 0.928 & 1.000 & 0.960 \\

        & Large
        & 0.920 & 0.980 & 0.949 & 0.608
        & 0.857 & 1.000 & 0.925 \\

        \midrule

        TPC-DS
        & Small
        & 1.000 & 1.000 & 1.000 & 0.288
        & 0.975 & 1.000 & 0.985 \\

        & Medium
        & 1.000 & 1.000 & 1.000 & 0.460
        & 0.977 & 1.000 & 0.988 \\

        & Large
        & 0.950 & 1.000 & 0.969 & 0.624
        & 0.937 & 0.968 & 0.951 \\

        \midrule

        Spider
        & Small
        & 0.958 & 1.000 & 0.978 & 0.000
        & 0.960 & 0.996 & 0.976 \\

        & Medium
        & 0.933 & 1.000 & 0.960 & 0.286
        & 0.962 & 0.995 & 0.978 \\

        & Large
        & 0.920 & 1.000 & 0.956 & 0.557
        & 0.955 & 1.000 & 0.975 \\

        \bottomrule
    \end{tabular}
    }
\end{table}

\subsection{Component Analysis}

\subsubsection{Component Ablation}

Without the Profiler, candidate selection and evolution use raw schemas and sampled values without semantic profiles.
Without the Selector, the Evolutor receives the complete existing RDB context together with the incoming semantic profile.
Without the Validator, the first proposal bypasses deterministic and semantic validation and revision.
Table~\ref{tab:ablation-results} summarizes the results.
Removing the Profiler lowers decision macro-F1 by 0.010--0.050 across the four benchmarks, with the largest decrease on MONDIAL.
Removing the Selector lowers it by 0.005--0.064, with the largest decrease on TPC-DS.
Removing the Validator lowers it by 0.014--0.134, again with the largest decrease on TPC-DS.



\subsubsection{Candidate Selection}

Table~\ref{tab:retrieval-results} evaluates MPNet retrieval on \textsc{Insert} and \textsc{Extend} cases, where the incoming table has an existing database relation as its reference target. 
Rel.Red.\ is the mean fraction of existing relations excluded from the candidate set.
Target Hit@5 is 1.000 in every group except MONDIAL Large (0.980), and target-column Hit@5 is at least 0.968, while Large contexts exclude 52\%--62\% of existing relations.
Retrieval substantially narrows the context, achieving a Target Hit@5 of 1.000 in 11 of the 12 groups and 0.980 in MONDIAL Large.
Target-retrieval misses therefore explain few errors on existing-target cases.


\begin{table}[t]
    \centering
    \caption{Validator size and revision outcomes.}
    \label{tab:validator-results}
    \scriptsize
    \setlength{\tabcolsep}{2.4pt}
    \resizebox{\columnwidth}{!}{
    \begin{tabular}{lrrrr rrrr}
        \toprule
        & \multicolumn{4}{c}{MONDIAL}
        & \multicolumn{4}{c}{TPC-DS} \\
        \cmidrule(lr){2-5}
        \cmidrule(lr){6-9}
        Validator
        & DAcc & Retry & Repair & Harm
        & DAcc & Retry & Repair & Harm \\
        \midrule

        \textsc{Qwen3.5-9B}
        & 0.933 & 0.044 & 0.000 & 0.500
        & 0.822 & 0.311 & 0.643 & 0.143 \\

        \textsc{Qwen3.5-27B}
        & 0.933 & 0.200 & 0.444 & 0.111
        & 0.822 & 0.400 & 0.389 & 0.111 \\

        \bottomrule
    \end{tabular}
    }
\end{table}

\subsubsection{Validation and Revision}

We assess validation through the \textsc{NoValidator} ablation and the revision trace of the complete pipeline.
The Validator requests revision for 21 Chinook, 23 MONDIAL, 58 TPC-DS, and 65 Spider cases.
Across these benchmarks, revision changes 7, 6, 30, and 29 initially incorrect operations to the reference operation, respectively, and changes 2, 8, 4, and 4 initially correct operations to incorrect ones.
The proposal-attempt budget is exhausted in 9, 9, 19, and 30 cases, respectively.

To isolate Validator capacity, we replace only the semantic-validation LLM with Qwen3.5-27B on a fixed 90-case subset, five cases from each size--operation cell of MONDIAL and TPC-DS.
Table~\ref{tab:validator-results} reports decision accuracy and the fractions of cases sent for revision (Retry), accepted after revision (Repair), and changed from a correct to an incorrect operation (Harm).
The larger Validator increases Retry from 0.044 to 0.200 on MONDIAL and from 0.311 to 0.400 on TPC-DS, while DAcc remains unchanged at 0.933 and 0.822, respectively. Repair rises from 0.000 to 0.444 on MONDIAL but falls from 0.643 to 0.389 on TPC-DS; Harm falls from 0.500 to 0.111 and from 0.143 to 0.111, respectively. 
Thus, replacing the 9B Validator with the 27B model prompts more revisions without improving decision accuracy, and its effect on accepted repairs varies by benchmark.

\begin{table}[tbp]
    \centering
    \caption{Backbone-LLM sensitivity on 90 benchmark cases.}
    \label{tab:core-llm-results}
    \scriptsize
    \setlength{\tabcolsep}{2.2pt}
    \resizebox{\columnwidth}{!}{
    \begin{tabular}{lrrrr rrrr}
        \toprule
        & \multicolumn{4}{c}{MONDIAL}
        & \multicolumn{4}{c}{TPC-DS} \\
        \cmidrule(lr){2-5}
        \cmidrule(lr){6-9}
        Backbone LLM
        & Cov. & DMF1 & PropF1 & SchEx
        & Cov. & DMF1 & PropF1 & SchEx \\
        \midrule

        Qwen3.5-2B
        & 1.000 & 0.354 & 0.462 & 0.400
        & 1.000 & 0.294 & 0.264 & 0.378 \\

        Qwen3-8B
        & 1.000 & 0.466 & 0.425 & 0.356
        & 0.978 & 0.335 & 0.266 & 0.356 \\

        Qwen3.5-9B
        & 1.000 & 0.934 & \textbf{0.713} & \textbf{0.578}
        & 1.000 & 0.811 & 0.444 & 0.489 \\

        Qwen3.5-27B
        & 1.000 & \textbf{0.956} & 0.694 & 0.556
        & 1.000 & \textbf{0.955} & 0.450 & \textbf{0.511} \\

        GPT-OSS-20B
        & 1.000 & 0.821 & 0.584 & 0.511
        & 0.978 & 0.921 & \textbf{0.466} & 0.489 \\

        DeepSeek-Coder-V2-Lite
        & 1.000 & 0.405 & 0.520 & 0.333
        & 0.978 & 0.285 & 0.301 & 0.378 \\

        Llama-3.1-8B
        & 0.933 & 0.152 & 0.429 & 0.422
        & 0.867 & 0.185 & 0.260 & 0.356 \\

        \bottomrule
    \end{tabular}
    }
\end{table}

\begin{figure}[t]
    \centering
    \includegraphics[width=\columnwidth]{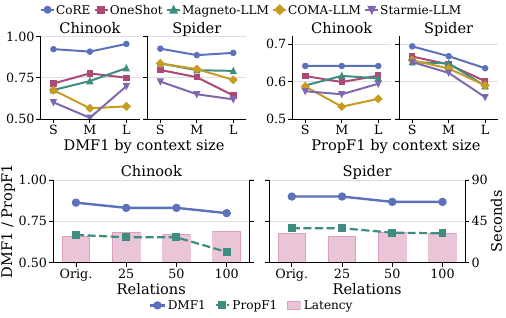}
    \caption{Natural and controlled scale sensitivity.}
    \label{fig:scale-robustness}
\end{figure}

\begin{figure}[t]
    \centering
    \includegraphics[width=\columnwidth]{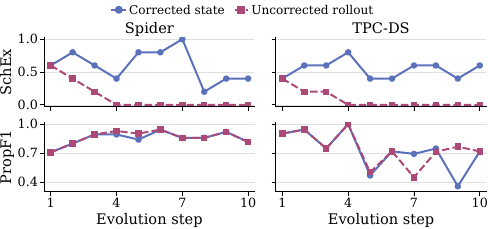}
    \caption{Corrected and uncorrected sequential evolution.}
    \label{fig:continuous-evolution}
\end{figure}

\subsubsection{Backbone LLM Sensitivity}

Table~\ref{tab:core-llm-results} varies the backbone LLM within \textsc{CoRE} on the same 90-case subset, covering Qwen3 and Qwen3.5 models~\cite{Qwen3Report,Qwen35ModelCard}, GPT-OSS-20B~\cite{OpenAI2025GPTOSS}, DeepSeek-Coder-V2-Lite~\cite{DeepSeek2024CoderV2}, and Llama-3.1-8B~\cite{Meta2024Llama31}.
Qwen3.5-27B achieves the highest decision macro-F1 on both benchmarks and the highest schema exact match on TPC-DS. Qwen3.5-9B leads MONDIAL in proposal F1 and schema exact match, whereas GPT-OSS-20B leads TPC-DS in proposal F1.
Apart from Qwen3.5-27B, GPT-OSS-20B, and the default Qwen3.5-9B, no backbone exceeds 0.466 decision macro-F1. Thus, \textsc{CoRE} runs across model families, while its evolution quality depends strongly on backbone capability.


\subsection{Robustness Analysis}

\subsubsection{Database Scale and Structural Complexity}

Figure~\ref{fig:scale-robustness} reports decision macro-F1 and PropF1 by context size on Chinook and Spider.
\textsc{CoRE} has the highest decision macro-F1 and PropF1 at every size on both benchmarks; its decision macro-F1 ranges from approximately 0.887 to 0.955, whereas Spider PropF1 falls from 0.694 to 0.636 from Small to Large.
Because size groups also differ in attribute volume and foreign-key density, these trends are observational; on TPC-DS, for example, decision macro-F1 falls from 0.797 to 0.718 as the mean number of existing attributes rises from 78.0 to 217.7 and FKs increase from
3.0 to 28.1.

Using random seed 42, we select 30 cases per dataset, evenly divided among the three evolution operations.
We increase each catalog to 25, 50, and 100 relations by adding renamed Spider distractors with no foreign-key links to the original catalog.
The incoming table, original catalog, and reference transition remain fixed, so only the relation count varies.
Target Hit@5 remains 1.0 at all scales.
At 100 relations, DMF1/PropF1 is approximately 0.799/0.563 on Chinook and 0.867/0.676 on Spider, versus 0.862/0.667 and 0.899/0.707 in the original contexts, and mean latency rises by at most 5.3\,s.
Distractors do not hide the retrieval target; remaining losses arise
later, mainly on Chinook.

\subsubsection{Sequential Evolution}

We construct five ten-step sequences for each of Spider and TPC-DS, each comprising four \textsc{Extend}, three \textsc{Create}, and three \textsc{Insert} transitions.
The corrected-state setting supplies the reference RDB before each transition as an idealized proxy for human review and correction, whereas uncorrected rollout carries forward the preceding predicted RDB.
Profile regeneration is exercised only in this setting, since single-arrival cases terminate before another profile lookup is required.

Figure~\ref{fig:continuous-evolution} shows that rollout SchEx reaches zero by the fourth transition on both benchmarks.
Averaged over the ten plotted steps, PropF1 remains similar for rollout and corrected-state execution: approximately 0.862 versus 0.853 on Spider and 0.746 versus 0.729 on TPC-DS.
Similar per-step PropF1 therefore does not prevent cumulative state divergence, motivating review before successive updates.

\subsubsection{Perturbation Robustness}

Table~\ref{tab:perturbation-results} compares clean and perturbed cases using decision accuracy and mean case-level proposal F1 (CaseF1), rather than the micro-aggregated PropF1 used in the main comparison.
Perturbation lowers CaseF1 by 0.365--0.517 for every method, whereas its effect on decision accuracy varies; on Spider, for example, \textsc{COMA-llm} falls from 0.916 to 0.656 and \textsc{Starmie-llm} from 0.754 to 0.628.
On the perturbed slices, \textsc{CoRE} retains the highest decision accuracy and CaseF1 on both benchmarks.
Because a case may carry several perturbation tags, these comparisons describe performance differences between slices rather than the isolated effects of individual transformations.

\begin{table}[t]
    \centering
    \caption{Robustness to incoming-table perturbations.}
    \label{tab:perturbation-results}
    \scriptsize
    \setlength{\tabcolsep}{2.0pt}
    \resizebox{\columnwidth}{!}{
    \begin{tabular}{lrrrr rrrr}
        \toprule
        & \multicolumn{4}{c}{TPC-DS}
        & \multicolumn{4}{c}{Spider} \\
        \cmidrule(lr){2-5}
        \cmidrule(lr){6-9}
        & \multicolumn{2}{c}{Clean}
        & \multicolumn{2}{c}{Perturbed}
        & \multicolumn{2}{c}{Clean}
        & \multicolumn{2}{c}{Perturbed} \\
        \cmidrule(lr){2-3}
        \cmidrule(lr){4-5}
        \cmidrule(lr){6-7}
        \cmidrule(lr){8-9}
        Method
        & DAcc & CaseF1
        & DAcc & CaseF1
        & DAcc & CaseF1
        & DAcc & CaseF1 \\
        \midrule








        \textsc{Magneto-llm}
        & 0.824 & 0.831
        & 0.724 & 0.457
        & 0.888 & 0.837
        & 0.734 & 0.450 \\

        \textsc{COMA-llm}
        & 0.710 & 0.856
        & 0.591 & 0.339
        & 0.916 & \textbf{0.878}
        & 0.656 & 0.405 \\

        \textsc{Starmie-llm}
        & 0.598 & 0.832
        & 0.613 & 0.324
        & 0.754 & 0.836
        & 0.628 & 0.413 \\

        \textsc{OneShot}
        & 0.654 & 0.852
        & 0.667 & 0.411
        & 0.828 & 0.859
        & 0.679 & 0.451 \\

        \textsc{CoRE}
        & \textbf{0.935} & \textbf{0.876}
        & \textbf{0.796} & \textbf{0.483}
        & \textbf{0.958} & 0.874
        & \textbf{0.851} & \textbf{0.509} \\

        \bottomrule
    \end{tabular}
    }
\end{table}

\begin{figure}[t]
    \centering
    \includegraphics[width=\columnwidth]{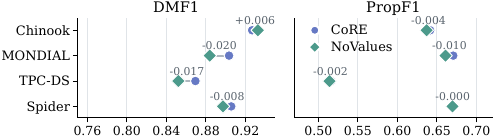}
    \caption{Effect of withholding sample values.}
    \label{fig:no-values-results}
\end{figure}

\subsubsection{Value Availability and Data Exposure}

Some deployments restrict access to table-cell values for privacy or confidentiality.
The \textsc{NoValues} variant removes raw sample values from online Profiler, Selector, and Evolutor inputs while retaining schema and constraint information.
Existing-relation profiles generated offline from sampled values are reused; neither configuration supplies raw sample values to the Validator.
Figure~\ref{fig:no-values-results} compares this input configuration with the complete CoRE framework.

\begin{table}[t]
    \centering
    \caption{Mean per-case latency and total LLM token usage.}
    \label{tab:efficiency-results}
    \scriptsize
    \setlength{\tabcolsep}{1.8pt}
    \resizebox{\columnwidth}{!}{
    \begin{tabular}{lrrrrrrrrrr}
        \toprule
        & \multicolumn{2}{c}{\textsc{Magneto-llm}}
        & \multicolumn{2}{c}{\textsc{COMA-llm}}
        & \multicolumn{2}{c}{\textsc{Starmie-llm}}
        & \multicolumn{2}{c}{OneShot}
        & \multicolumn{2}{c}{CoRE} \\
        \cmidrule(lr){2-3}
        \cmidrule(lr){4-5}
        \cmidrule(lr){6-7}
        \cmidrule(lr){8-9}
        \cmidrule(lr){10-11}
        Dataset
        & Lat. & Tok. (k)
        & Lat. & Tok. (k)
        & Lat. & Tok. (k)
        & Lat. & Tok. (k)
        & Lat. & Tok. (k) \\
        \midrule
        Chinook
        & 29.7 & 17.8
        & 16.3 & 6.1
        & 44.4 & 6.2
        & 15.8 & 9.8
        & 37.5 & 17.0 \\
        MONDIAL
        & 42.0 & 16.2
        & 12.2 & 5.7
        & 25.1 & 5.5
        & 11.7 & 9.7
        & 33.1 & 14.5 \\
        TPC-DS
        & 47.5 & 34.4
        & 23.6 & 13.6
        & 43.5 & 14.1
        & 26.2 & 33.0
        & 66.8 & 47.4 \\
        Spider
        & 29.7 & 15.4
        & 11.9 & 5.9
        & 26.2 & 5.7
        & 14.1 & 9.6
        & 36.7 & 16.0 \\
        \bottomrule
    \end{tabular}
    }
\end{table}

In \textsc{NoValues}, target-table accuracy remains nearly unchanged.
Relative to the complete framework, decision macro-F1 changes by $-0.020$ to $+0.006$ and proposal F1 by $-0.010$ to $0.000$ across the four benchmarks.

\subsection{Efficiency and Cost}

Table~\ref{tab:efficiency-results} reports mean recorded task-loop latency and total LLM token usage (input plus output) per evaluable case.
\textsc{CoRE} is slower and uses more tokens than \textsc{OneShot}, reflecting the additional profiling, candidate selection, evolution, and validation stages.
Some matcher-plus-LLM adapters use fewer tokens but do not consistently achieve lower latency than \textsc{CoRE}.
The reported means for \textsc{Magneto-llm} exclude cases without evaluable output.

\begin{figure}[t]
    \centering
    \includegraphics[width=\columnwidth]{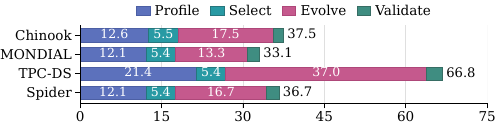}
    \caption{\textsc{CoRE} runtime by stage (s).}
    \label{fig:stage-runtime}
\end{figure}

To localize this overhead, Figure~\ref{fig:stage-runtime} decomposes \textsc{CoRE}'s recorded latency by stage.
Profiling and evolution dominate runtime, while MPNet selection contributes approximately 5.4--5.5\,s per case and validation 1.9--2.9\,s.
\textsc{OneShot} makes one recorded LLM call per case; \textsc{CoRE} averages 3.21--3.61 LLM calls per case, including failed runs.


\section{Discussion and Limitations}
\label{sec:discussion}


\noindent\textit{Findings.}
Near-complete target recall for \textsc{Insert} and \textsc{Extend} shows that retrieval usually supplies the target relation; end-to-end quality also depends on the evolution decision and proposal.
Replacing rule-based adapters with the Evolutor improves all three adapted matchers.
Component ablations show consistent gains in decision macro-F1 from semantic profiling and candidate selection (Table~\ref{tab:ablation-results}).
Experiments with seven backbones show that model choice matters, but larger models are not always better.
A larger Validator increases revision frequency without consistent gains in final proposal quality.
Motivated by documented privacy risks in LLM data handling~\cite{Li2024LLMPBE}, the \textsc{NoValues} study evaluates data minimization~\cite{Shaowang2025DataMinimization}.
Relative to the complete framework, \textsc{NoValues} changes decision macro-F1 by at most 0.020 and proposal F1 by at most 0.010 in absolute terms.

\noindent\textit{Scope and limitations.}
\textsc{CoRE} handles incoming-table transitions that insert into, extend, or create one primary relation.
Deletion, relation splitting or merging, coordinated decisions over multiple incoming tables, entity resolution, duplicate reconciliation, and value transformation require separate mechanisms; structural correctness therefore does not establish instance-level semantic consistency.

The benchmark evaluates controlled, source-consistent transitions synthesized from static reference databases.
Its combined perturbations measure robustness to transformation mixtures; they do not estimate the isolated effect of each transformation.
Evaluation uses the restored source schema as the reference design.
The human study shows that some operation choices admit reasonable alternatives, so reference-based metrics should be interpreted alongside human judgments.

The sequential evaluation runs five ten-step sequences per dataset under corrected and uncorrected execution and characterizes cumulative divergence; recovery after divergence remains open.
The Validator assesses proposal previews; live deployment requires DBMS execution and safety checks.

\section{Related Work}
\label{sec:related}

\noindent\textit{Schema matching and mapping.}
Schema matching identifies correspondences between heterogeneous schema elements using names, types, constraints, values, and structural context~\cite{Rahm2001SchemaMatching}.
Classical matchers combine linguistic, structural, and instance-level signals, and Valentine systematizes their evaluation for dataset discovery~\cite{Madhavan2001Cupid,Melnik2002SimilarityFlooding,Do2002COMA,Koutras2021Valentine}.
Recent approaches such as Magneto use learned representations and foundation models, which also support broader data-wrangling tasks~\cite{Liu2025Magneto,Narayan2022FoundationWrangling}.
Schema-mapping systems such as Clio construct executable transformations between source and target schemas, which data exchange uses to populate the target~\cite{Haas2005Clio,Fagin2005DataExchange}.
These matching and mapping tasks typically take the source and target schemas as given, whereas incoming-table-driven evolution must first decide whether the data belongs in an existing relation, extends it, or requires a new one.

\noindent\textit{Table discovery and dependency evidence.}
Data-discovery systems retrieve related sources through discovery graphs and union or join compatibility~\cite{Fernandez2018Aurum,Nargesian2018TableUnion}.
Recent systems use contextualized representations and foundation models for the same retrieval problem~\cite{Khatiwada2023SANTOS,Fan2023Starmie,Dong2023DeepJoin,Kayali2024Chorus}.
LakeBench separates join and union discovery in evaluation, while ALITE integrates retrieved tables after discovery~\cite{Deng2024LakeBench,Khatiwada2022ALITE}.
Data profiling recovers functional dependencies for normalization and redesign and inclusion dependencies for candidate cross-relation references~\cite{Papenbrock2015FDDiscovery,Su2024ApproxIND}.
These methods find related tables and structural dependencies, but do not decide which database-level change an incoming table requires.

\noindent\textit{Database design and schema evolution.}
Classical work synthesizes normalized schemas from functional dependencies, later systems support interactive design, schema revision, and completeness-aware design, and recent work uses LLMs to infer conceptual schemas from raw tables~\cite{Bernstein1976Synthesis,Chai2008SchemaRevision,Qian2010CRIUS,Wei2019EmbeddedFD,Wu2026ConceptualSchema}.
The schema-evolution systems discussed here typically operate after a target schema or intended change has been specified, deriving migrations, preserving access across schema versions, maintaining co-existing versions, or executing changes online~\cite{Curino2008PRISM,Curino2013Automating,Moon2008TransactionTime,Herrmann2017ParallelRealities,Rae2013F1,Tianxun2022tesseract}.
EvolveDB derives migration strategies from an administrator-supplied target model, while other work recommends changes from evolution histories or studies downstream robustness~\cite{Eckwert2025EvolveDB,Bleifuss2025SchemaRecommendation,Zhang2025EvoSchema}.
\textsc{CoRE} addresses the step these lines leave open: inferring a localized structural change for an incoming table in its relational context.

\noindent\textit{Agentic data management.}
LLM agents coordinate multi-stage data-management tasks.
D-Bot and Panda support database diagnosis~\cite{Zhou2024DBot,Singh2024Panda}.
AOP constructs and adjusts semantic-operator pipelines for complex data queries~\cite{Wang2025AOP}.
Broader work systematizes LLM-based data management~\cite{Li2024LLMDataManagement} and motivates database architectures designed for agent exploration and feedback~\cite{Liu2026AgentFirst}.
\textsc{CoRE} applies this coordination to schema evolution, pairing specialized reasoning components with deterministic structural validation.

\section{Conclusion}
\label{sec:conclusion}




We introduced \textsc{CoRE} as a framework for incoming-table-driven RDB evolution, jointly inferring the operation, target relation, attribute placements, and structural actions while preserving unaffected structure. 
Its three stages prepare semantic and relational evidence, jointly infer the required changes, and validate explicit proposals before application.

Across 1,100 controlled cases from Chinook, MONDIAL, TPC-DS, and Spider, \textsc{CoRE} leads the evaluated methods in decision macro-F1, target-table accuracy, and proposal F1.
When raw cell values are withheld, decision macro-F1 changes by $-0.020$ to $+0.006$ and proposal F1 by $-0.010$ to $0.000$ across the four benchmarks.
Ablations show consistent gains in decision macro-F1 from profiling and candidate selection.
Future work will improve fine-grained structural prediction and develop recovery mechanisms for state divergence during longer evolution sequences.

\bibliographystyle{IEEEtran}
\bibliography{references}

\begin{IEEEbiography}[{\includegraphics[width=1in,clip,keepaspectratio]{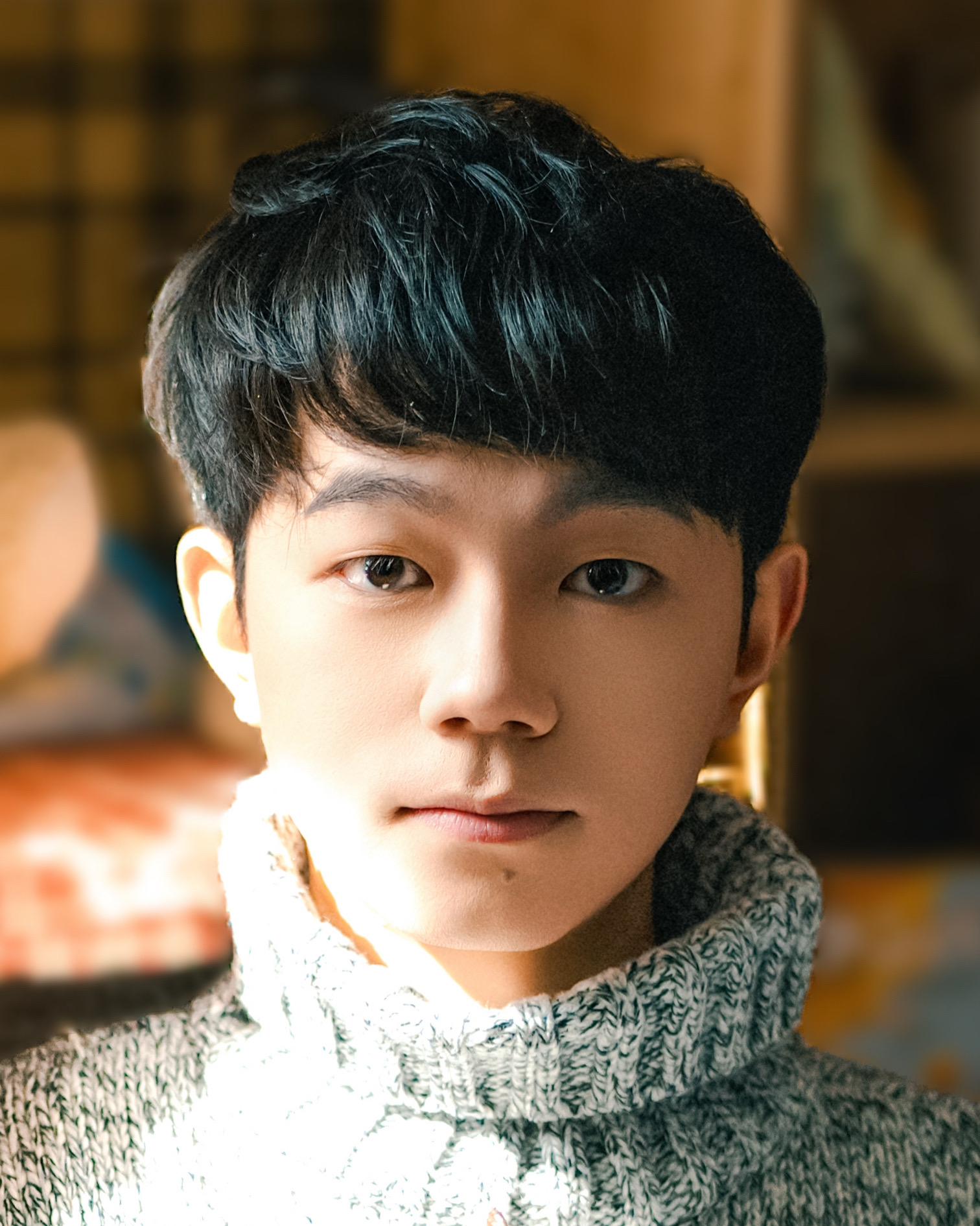}}]{Runze Li}
received the B.S. and M.S. degrees from the University of New South Wales (UNSW), Sydney, NSW, Australia, in 2022 and 2024, respectively. He is currently pursuing the Ph.D. degree in computer science and engineering at UNSW, Sydney, NSW, Australia. His research interests include machine learning and AI for time-series and tabular data.
\end{IEEEbiography}
\begin{IEEEbiography}[{\includegraphics[trim=0 65.775bp 0 0,clip,width=1in,height=1.25in,keepaspectratio]{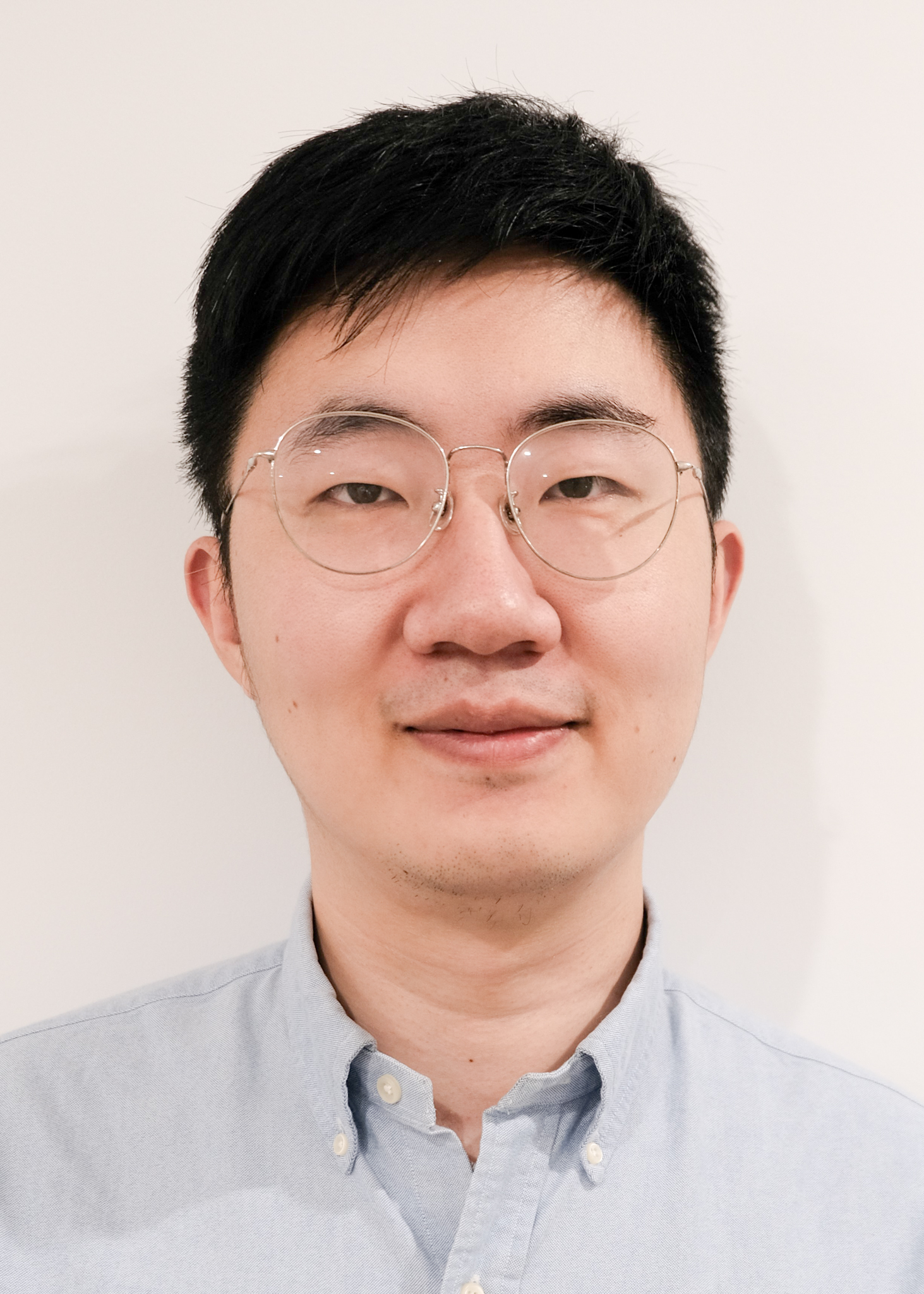}}]{Hanchen Wang}
is an ARC DECRA Fellow and senior lecturer at AAII, FEIT, University of Technology Sydney, Australia.
He received a B.Sc. degree from Zhejiang University, China in 2016, and a Ph.D. degree from the University of Technology Sydney, Australia in 2021. 
He was a postdoctoral associate at the University of New South Wales, Australia. 
His research interests include graph data management and machine learning.
\end{IEEEbiography}
\begin{IEEEbiography}[{\includegraphics[width=1in,clip,keepaspectratio]{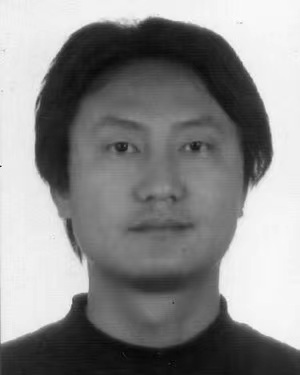}}]{Ying Zhang}
is a Professor at the University of Technology Sydney, Australia. He received his B.Sc. and M.Sc. degrees in computer science from Peking University, and the Ph.D. degree in computer science from the University of New South Wales. His research interests include query processing and analytics on large-scale data with a focus on graphs and high-dimensional data.
\end{IEEEbiography}
\begin{IEEEbiography}[{\includegraphics[trim=0 0 0 9.375bp,clip,width=1in,height=1.25in,keepaspectratio]{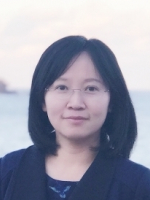}}]{Wenjie Zhang}
is a Professor, IEEE Fellow, Head of the Data and Knowledge Research Group and Deputy Head of School (Research) in the School of Computer Science and Engineering, the University of New South Wales, Australia. 
Her research interests include large-scale data management and analytics, complex data processing and data-centric AI. 
Since 2008, she has published more than 300 research papers including over 240 papers in top database venues such as TKDE, TODS, VLDBJ, SIGMOD, VLDB, and ICDE.
In 2019, she received the Chris Wallace Award from Australasian Computing Research and Education (CORE).
She serves as an Associate Editor for TKDE, Associate Editor for VLDBJ, Associate Editor for PVLDB 2022 and 2023, and (senior) PC member for leading conferences in database and data mining.
\end{IEEEbiography}

\end{document}